\pdfoutput=1
\documentclass[aip,pop,reprint,amsmath,amssymb,longbibliography,floatfix]{revtex4-2}

\usepackage{graphicx}

\begin{document}

\title{High-yield design options for a next-generation indirect-drive inertial confinement fusion facility}

\author{C. R. Weber}
\author{D. S. Clark}
\author{S. Davidovits}
\author{B. Z. Djordjevic}
\author{D. E. Hinkel}
\author{T. M. Johnson}
\author{A. L. Kritcher}
\author{O. L. Landen}
\affiliation{Lawrence Livermore National Laboratory, Livermore, California 94550, USA}

\date{\today}

\begin{abstract}
Indirect drive on a future 10~MJ, 351 nm laser facility would deliver high fusion yields well above those demonstrated on the National Ignition Facility (NIF).
The predictions for performance depend on the available fuel mass, and also on how much risk is acceptable in the extrapolation.
Starting from current NIF ignition-class implosions, we compare two design paths: hydro-scaling the three-shock 1.05~mm inner radius high-density carbon (HDC) ignition platform to 1.9~mm, and a larger (3.0~mm) plastic (CH) capsule freed from the hydro-scale constraint.
The hydro-scaled HDC branch preserves NIF-like implosion dynamics, produces 144~MJ of yield, and increases the generalized Lawson margin by about a factor of 2.0 over the 2.2~MJ NIF experiment that produced 5.2~MJ of fusion energy and target gain near 2.4.
Thickening the deuterium--tritium ice above the strict hydro-scale value raises the predicted yield further, but sacrifices hot-spot margin for yield.
This path can reach 320~MJ of yield before its no-alpha $\mathrm{EP}^2$ falls below the NIF reference conditions.
The CH branch uses a larger, cooler hohlraum and assembles up to $4.4\times$ the fuel mass of the hydro-scaled HDC point.
A representative design gives 600~MJ in 1D simulations at 2.8~MJ absorbed energy, 353~km\,s$^{-1}$ implosion velocity, and fuel adiabat 2.2.
Larger capsules beyond hydro-scaling depart from tested physics, igniting at lower velocities and with longer scaled coast times.
This work shows how picket strength, peak power, capsule scale, and fuel thickness can push the physics into a more conservative space.
\end{abstract}

\maketitle

\section{Introduction}

Ignition on the National Ignition Facility (NIF) provides a demonstrated starting point for estimating the fusion yield available from a larger indirect-drive inertial confinement fusion (ICF) facility.
In this study we explore the yields available from a 10~MJ laser and map how performance trades against symmetry and stability risk.\cite{Kritcher2024,Kritcher2024Gain,Zylstra2022,Patel2020,Hurricane2019}

A next-generation high-energy-density (NGHED) facility would extend the laser energy and target scale enough to address several goals that are out of reach on NIF.
First, the U.S. Department of Energy (DOE) and national ICF program have long identified high-yield laboratory microfusion as a goal for testing material models, hydrodynamics, and radiation flow at extreme conditions.\cite{Hogan1989LMF,Koonin1991ICFReview,NNSABlueprint2024}
Second, to realize energy production through inertial fusion energy (IFE), much higher gains (energy output / laser energy) need to be achieved, requiring the margin afforded by a larger driver.\cite{Atzeni2009LaserDriven,Goncharov2024GainRequirements}
IFE-relevant targets that are easier and cheaper to produce could be tested on such a facility.
Finally, the larger driver would create higher-yield, longer-duration burning plasmas for fundamental-science measurements, including burn-wave stability, stellar-relevant nuclear cross sections, plasma-screening tests, and opacity or radiation-flow benchmarks.\cite{Casey2017StellarCore,GatuJohnson2017NuclearAstrophysics,Remington2006ExperimentalAstrophysics}

The three-shock high-density carbon (HDC) design that ignited on NIF found the laboratory conditions that produce a propagating burn wave.
Experiment N210808 reached ignition using 1.92~MJ of laser energy, driving the fuel to roughly 400~km\,s$^{-1}$ and a fuel adiabat $\alpha$ near 2.6.\cite{IndirectDriveICF2022Lawson,Kritcher2022LawsonDesign,Kritcher2024}
Here $\alpha=P/P_{\rm Fermi}$, where $P$ is the pressure on the mass-averaged fuel isentrope at peak implosion velocity, evaluated at $1000~{\rm g\,cm^{-3}}$, and $P_{\rm Fermi}$ is the Fermi-degenerate deuterium--tritium (DT) pressure at the same density, following Ref.~\onlinecite{Haan2011}.
N221204 then raised the fusion output by driving a thicker capsule with a longer 2.05~MJ pulse and increased cross-beam energy transfer (CBET), which transfers power between overlapping laser cones through an ion-acoustic wave.
These changes increased the total areal density and DT burnup without losing symmetry control.\cite{Michel2010CBETSymmetry,Kritcher2024,Pak2024TargetGain}
This trend continued in HDC experiments using 2.2~MJ of laser energy, including N240210, which produced 5.2~MJ and a target gain near 2.4.\cite{Hurricane2024PresentUnderstanding,Kritcher2024Gain,Kritcher2025ProgressGain}
These experiments identify the minimum requirements for a hot spot that ignites a propagating burn wave.
The final yield responds strongly to total $\rho R$, a trend we want to exploit in the next-generation facility.\cite{Kritcher2024,Pak2024TargetGain,Landen2024}

Extrapolating indirect drive from 2.2~MJ to 10~MJ continues the trend demonstrated on NIF.
The total fusion yield is the product of the burnup fraction and the total fuel mass.
The burnup fraction of an igniting compressed shell is approximately $\rho R / (H + \rho R)$, with $H \simeq 6$--$7\;{\rm g\,cm^{-2}}$,\cite{Atzeni2009LaserDriven,Landen2024} so increased scale can raise the yield in two ways: through a larger burnup fraction and through more fuel mass.
In this work we explore two design paths.
The first path is a conservative HDC direction, where the present ignition platform is hydro-scaled by a factor $S$ that sets the capsule and hohlraum dimensions, laser spot sizes, and pulse duration.
A nominal $S^2$ laser-power scaling preserves laser intensity; the correction to this scaling from the hohlraum energetics is described below.
The second path is a larger-capsule plastic (CH) direction, where the capsule and hohlraum are no longer tied to one hydro-scale factor and the fuel mass is increased while keeping key metrics near igniting NIF conditions.

\section{Facility assumptions and design methodology}

The study assumes a next-generation indirect-drive facility with 10~MJ of laser energy at 351 nm, 384 beams, and a peak power of 1.5~PW.
Relative to NIF, this is roughly five times the laser energy, twice the beam count, and about three times the peak power.
These parameters are a starting point for exploring the target physics rather than a settled facility design; the conclusions here would iterate with technology and cost constraints on beam count, peak power, and pulse-shaping flexibility.
The design constraints were chosen to keep the study close to current ignition physics:
\begin{enumerate}
\item the hot-spot ignition criteria must exceed those achieved in current NIF ignition experiments,
\item the fuel adiabat should remain close to what has worked in current igniting implosions, $\alpha \sim 2.5$, staying far above the low $\alpha \sim 1.5$ CH implosions that were predicted to have high gain but showed large instability growth in early NIF experiments,\cite{Smalyuk2017LowHighFoot}
\item the implosion should retain at least 5\% of the initial ablator mass at the end of acceleration,\cite{Hinkel2020DopantLevels}
\item the future facility should have greater flexibility in cone-fraction tuning than NIF so that symmetry can be adjusted with less dependence on wavelength detuning and CBET, and
\item hydrodynamic-instability growth must be evaluated with the best available modeling practices.
\end{enumerate}

These constraints ensure the NGHED designs benefit from the experience gained from over a decade of NIF experiments.
Simulations favor low-adiabat designs because the fuel compresses further and reaches higher hot-spot pressure, which led to early NIF experiments at $\alpha \sim 1.5$ with a CH ablator.
These experiments performed poorly in part because the low adiabat increased instability growth and mix.\cite{Smalyuk2017LowHighFoot,Clark2018AblatorCapsulePhysics}
Increasing the foot to $\alpha \sim 2.4$ reduced measured 3D ablation-front growth by about a factor of 5--10 in CH growth experiments, but it also moved the implosions away from the highest-compression part of the design space.\cite{Smalyuk2017LowHighFoot}
Ignition was ultimately achieved at $\alpha \sim 2.5$ with an HDC ablator.\cite{Kritcher2022LawsonDesign,IndirectDriveICF2022Lawson,Kritcher2024}
Experience and detailed calculation also motivate retaining $\gtrsim5\%$ of the original ablator mass late in the implosion to shield against hard-x-ray preheat and avoid developing additional instability growth at the fuel surface.\cite{Hurricane2017,Clark2018AblatorCapsulePhysics,Hinkel2020DopantLevels}
Here the retained mass is evaluated at peak fuel velocity, using a radiation-temperature cutoff to separate the cold ablator from heated blowoff.
These constraints keep the design tied to NIF-tested conditions rather than seeking the highest simulated yield.

The primary metric for evaluating the robustness of these designs is the generalized Lawson criterion (GLC).\cite{Lindl2018,IndirectDriveICF2022Lawson}
The classic Lawson criterion\cite{Lawson1957Criterion} establishes the conditions for a burning plasma based on the product of density, temperature, and confinement time ($n T \tau$).
In the context of ICF, where the confinement is inertial and dynamic, a generalized form is employed that relates the burn-averaged hot-spot pressure ($P_{\rm bn}$) and hot-spot energy ($E_{\rm hs}$) to the ignition threshold,\cite{Lindl2018,IndirectDriveICF2022Lawson}
\begin{equation}
\mathrm{GLC} \propto \frac{P_{\rm bn}}{280 \text{ Gbar}} \sqrt{\frac{E_{\rm hs}}{4 \text{ kJ}}}.
\end{equation}
We compute the burn-averaged pressure by weighting each pressure element by the local reaction rate.
The hot-spot energy is defined as the internal energy of the fuel that makes up 99\% of the yield at bang time.
Both quantities are computed with alpha-particle energy and momentum deposition disabled (``no-alpha'' simulations), so the metric measures the hydrodynamic assembly rather than the alpha-amplified result.
Throughout the paper we track the equivalent quantity $\mathrm{EP}^2 \equiv E_{\rm hs} P_{\rm bn}^2 \propto \mathrm{GLC}^2$ and use it to relate new NGHED designs to NIF.

For the conservative path, the HDC capsule and hohlraum are hydro-scaled from the NIF platform with scale factor $S$, so that characteristic length and time scale as $S$.\cite{Baker2022Hydroscaling,Nora2014HydroEquivalentIgnition}
Under ideal scaling conditions, the opacity of the ablator would also scale by $1/S$ to preserve the optical depth and achieve a self-similar preheat profile and pressure gradients.
We can accomplish this in part by reducing the dopant concentration by $1/S$, but cannot change the opacity of the base ablator (typically carbon) unless switching to a lower atomic number material at equivalent density.
This is discussed in more detail in the next section.
The chosen solution is therefore to vary the HDC ablator thickness, the radiation drive, or both to recover the NIF-like implosion velocity.

The energetics of the hohlraum also do not scale perfectly.
To hydro-scale at a fixed radiation temperature, we start with a geometric estimate in which the required laser energy scales with the hohlraum volume as $S^3$.
Since the pulse duration scales as $S$, this estimate gives a laser power proportional to $S^2$.
The hohlraum wall heating, however, is diffusive: the Marshak depth advances approximately as $x\propto t^{0.5}$, so the heated wall volume, and therefore the wall-loss energy at fixed radiation temperature, scales as $S^2 S^{0.5}=S^{2.5}$.\cite{RosenHammer2005WallLoss,Meezan2010HohlraumEnergetics,Town2011HohlraumEnergetics}
Since the wall is the main energy sink, the overall energetics are found to scale as $S^{2.6}$ in simulations, requiring the laser power to scale as $S^{1.6}$.
This leads to a hydro-scale factor of $S=(10/2.2)^{1/2.6}=1.8$ when scaling a 2.2~MJ NIF design to 10~MJ.
While the required laser energy scales as $E_{\rm laser}\propto S^{2.6}$, the implosion's hot-spot energy at fixed pressure will still scale with the volume, $E_{\rm hs}\propto S^{3}$.
The ignition criterion $\mathrm{GLC} \propto \sqrt{\mathrm{EP}^2}$ therefore scales as $S^{3/2}$, giving a GLC about $2.4\times$ larger at $S=1.8$, pushing it into robustly igniting territory.

For the large-capsule CH designs we relax the hydro-scale constraint, giving more design freedom to explore the potential fusion performance of a next-generation facility.
We vary hohlraum scale, capsule scale, fuel thickness, picket strength, shock timing, and peak laser power.
For each point, the ablator thickness and dopant are adjusted to keep about 5\% of the initial ablator mass at peak fuel velocity and a stable fuel--ablator interface Atwood number.
The three shocks are retimed for each pulse; the 90~TW baseline has $\alpha=2.24$, and increasing the picket to 150~TW raises $\alpha$ to 3.46.

The hohlraum drive was calculated in LASNEX using the LASNEX Hohlraum Template (LHT) common model.\cite{Zimmerman1977LASNEX,Strozzi2024LHTMagnetizedImplosions}
The hohlraum model was calibrated by adjusting wall opacity multipliers to match the measured drive on a suite of experiments that span both hohlraum and capsule scales.\cite{Jones2017PredictiveHohlraumModel,Clark2024AblatorDefects}
Since the chamber beam arrangement has yet to be determined, the present calculations retain the NIF cone angles and beam geometry.
Symmetry is tuned by adjusting the imposed power balance between cones.
Inline CBET calculations will be done in the future once facility constraints are better understood.
The hohlraum drive is then used as the source for 1D and 2D capsule-only HYDRA calculations, with the 2D CH cases using $0.04^\circ$ angular resolution (modes $\le 500$), CH roughness at the National Ignition Campaign specification, and surrogate tent and fill-tube perturbations.\cite{Marinak2001,Hammel2016TentPerturbation,Weber2017AlternativeSupports,Weber2020}
Yields are taken from simulations with alpha deposition, and the no-alpha $\mathrm{EP}^2$ from the corresponding calculation with the same geometry and imposed drive.
This workflow is used to rank design directions and identify margins rather than to predict absolute yields.

Maximizing the fusion yield alone is not sufficient; the designs must also retain enough margin to ignite after realistic degradations.
For the metric we are using in this work, the nominal ignition threshold is $\mathrm{EP}^2 \simeq 314\;{\rm MJ\,Gbar^2}$.
The 2.2~MJ three-shock HDC design (N240210) has a 1D $\mathrm{EP}^2$ of $740\;{\rm MJ\,Gbar^2}$, and the difference between these numbers is margin that instabilities and 3D low-mode asymmetries consume.
Since the exact level of these degradations depends on target quality and the final facility configuration, extrapolating them is uncertain.
The design choice made here is therefore to compare against the full 1D value, $\mathrm{EP}^2_{\rm NIF}=740\;{\rm MJ\,Gbar^2}$: a next-generation design that reaches the N240210 $\mathrm{EP}^2$ should tolerate NIF-like degradations and still ignite.
Plotted $\mathrm{EP}^2$ values are normalized to $\mathrm{EP}^2_{\rm NIF}$.

\section{Hydrodynamic scaling of the NIF HDC ignition platform}
\label{sec:hydrodynamic_scaling}

\begin{figure}
\centering
\includegraphics[width=\columnwidth,keepaspectratio]{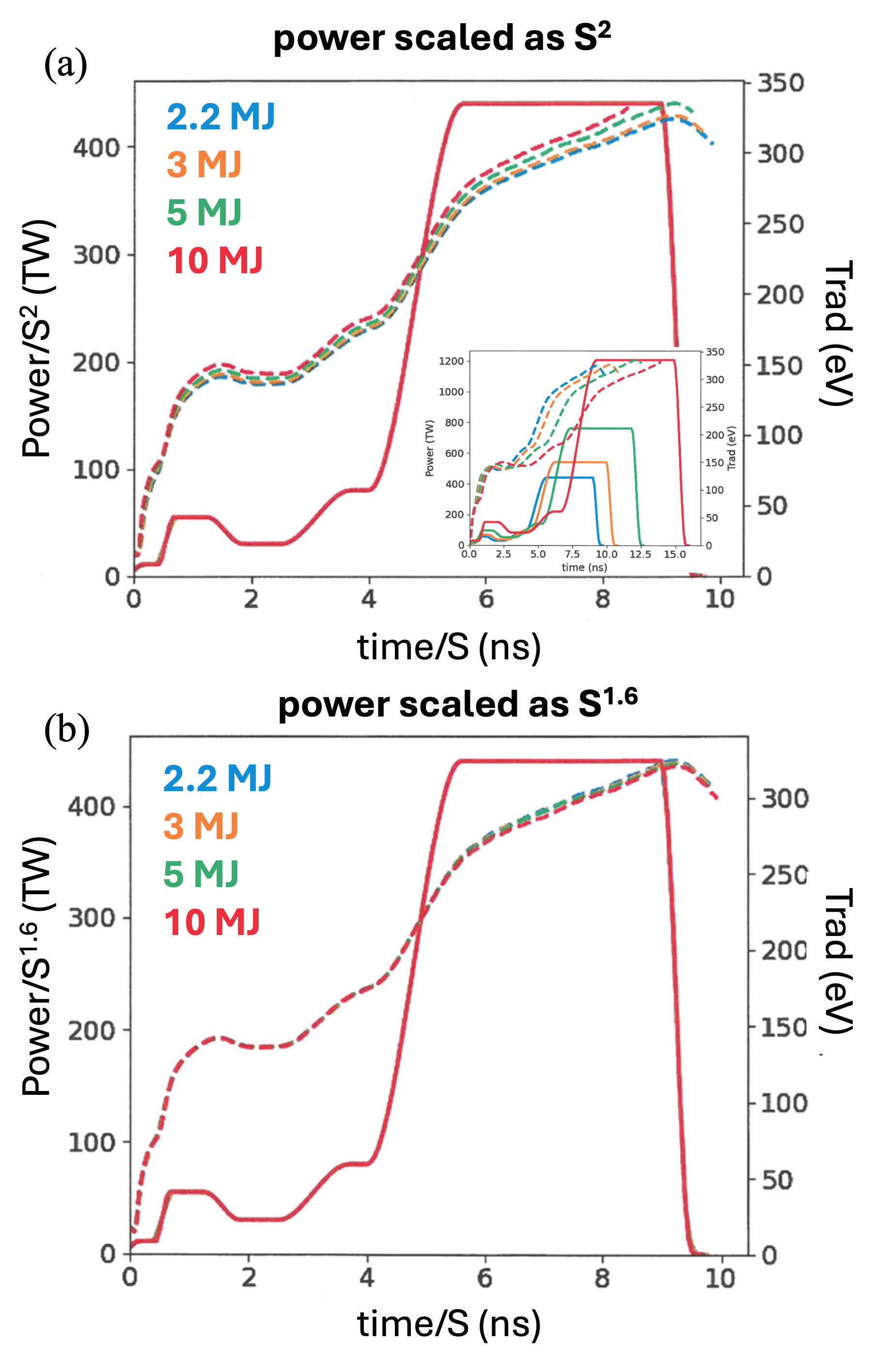}
\caption[Facility-scale radiation-drive scaling]{Scaled laser power (solid curves, left axes) and radiation temperature (dashed curves, right axes) for 2.2 (blue), 3 (orange), 5 (green), and 10~MJ (red).
(a) Peak power proportional to $S^2$; the inset shows the corresponding unscaled power and radiation-temperature histories.
(b) Peak power proportional to $S^{1.6}$, for which the four radiation-temperature histories nearly overlap and give the $S\simeq1.8$ hydro-scale used here.}
\label{fig:hohl_scale}
\end{figure}

\begin{figure*}[tp]
\centering
\includegraphics[width=\textwidth]{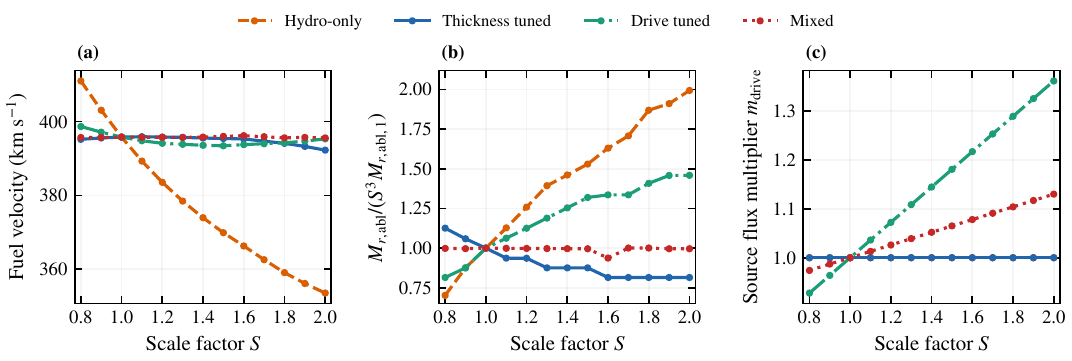}
\caption[Hydrodynamic-scaling corrections]{(a) Peak fuel velocity, (b) scaled remaining ablator mass, normalized to the baseline, and (c) applied radiation-flux multiplier.
All four sequences reduce dopant concentration by $1/S$.}
\label{fig:hydroscale_strategy_summary}
\end{figure*}

Hydro-scaling the NIF HDC ignition platform is the conservative path to high yield because it keeps the capsule, hohlraum, and pulse close to demonstrated ignition physics, but two pieces do not scale self-similarly: hohlraum wall loss and ablator blowoff.
Figure~\ref{fig:hohl_scale} shows how the required hohlraum drive scales.
We start from N240210 and scale all time and space dimensions by $S$, including the laser spot sizes.
The laser power is scaled by $S^2$ in Fig.~\ref{fig:hohl_scale}(a) and $S^{1.6}$ in Fig.~\ref{fig:hohl_scale}(b).
The $S^2$ power scaling overdrives the larger hohlraum in Fig.~\ref{fig:hohl_scale}(a), because the laser energy grows as $S^3$ while the dominant wall loss grows more slowly, approximately as $S^{2.5}$.
Reducing the laser energy scaling to $S^{2.6}$ keeps the radiation-temperature history nearly fixed: the wall term follows the Marshak $\sqrt{t}$ scaling, while the laser entrance hole (LEH) loss and capsule absorption remain closer to geometric $S^3$ scaling.

The hohlraum scaling fixes the incident radiation history, but the capsule response still changes because the ablator opacity is not fully scalable.
In an ideal similarity transformation, all radii and layer thicknesses would scale by $S$, the drive time would scale by $S$, and the ablator opacity would scale by $1/S$ so that the optical depth and preheat profile remain self-similar.
The dopant opacity can be reduced in this way, but the base ablator opacity cannot.
This limitation results in a larger optical depth through the ablated plasma between the ablation front and the hohlraum drive, reducing heating of the dense ablation front.

Figure~\ref{fig:hydroscale_strategy_summary} shows four capsule strategies for hydro-scaling, where $S$ multiplies the capsule dimensions and drive-pulse duration.
The first option is to scale all dimensions and reduce the dopant concentration by $1/S$, leaving the source amplitude unchanged.
This ``hydro-only'' strategy results in the fuel velocity falling from $395.8\;{\rm km\,s^{-1}}$ at $S=1$ to $359.1\;{\rm km\,s^{-1}}$ at $S=1.8$, with the fraction of its initial ablator remaining rising from 5.5\% to 10.4\%.
The velocity can be recovered by thinning the initial ablator\cite{Clark2018ModelingProjectingNIF} (``thickness tuned''), with $\delta h_{\rm abl}=-40\;\mu{\rm m}(S-1)$ recovering $394.1\;{\rm km\,s^{-1}}$ at $S=1.8$.
At this scale the thickness correction removes $32\;\mu$m from the hydro-scaled ablator.
The remaining fraction is 5.75\% of the thinned capsule's initial ablator, close to the 5.5\% baseline.
Because the initial mass is lower, the ``thickness tuned'' remaining mass is 4.5\% of a pure $S^3$ scale-up (shown in Fig.~\ref{fig:hydroscale_strategy_summary}(b)).

Instead of changing the capsule thickness, capsule-only simulations find that the radiation drive can be increased until it recovers the original velocity (``drive tuned,'' a linear-in-$S$ multiplier on the frequency-dependent radiation flux).
Multiplying the drive by $m_{\rm drive}(S)=1+0.362\,(S-1)$ gives $394.3\;{\rm km\,s^{-1}}$ at $S=1.8$, but leaves 7.8\% of the initial ablator mass compared with 5.5\% for the $S=1$ baseline.
At $S=1.8$, the drive-tuned multiplier adds 28.9\% to the applied flux, corresponding to a 6.6\% increase in the radiation temperature.
Combining the two corrections (``mixed''), thinning the ablator by $27.15\;\mu{\rm m}(S-1)$ and increasing the drive by $1+0.13\,(S-1)$ ($m_{\rm drive}=1.10$ at $S=1.8$), simultaneously recovers the velocity and scaled remaining ablator mass.

A simple rocket model connects these changes in velocity and remaining mass.\cite{Landen2021FuelConvergence,Harrach1984InertialEffects}
If $M_r=M_f+M_{r,\rm abl}$ is the remaining accelerated mass of fuel and ablator, with $M_0$ its initial value, then
\begin{equation}
 V_{\rm sh}\simeq u_{\rm eff}\ln\left(\frac{M_0}{M_r}\right).
 \label{eq:hydroscale_rocket}
\end{equation}
Here $u_{\rm eff}$ is the effective exhaust velocity, averaged over logarithmic mass loss.
The shell velocity $V_{\rm sh}$ is the mass-weighted inward velocity of the fuel and remaining ablator.
It is $377\;{\rm km\,s^{-1}}$ for the $S=1$ simulation, compared with the fuel velocity of $396\;{\rm km\,s^{-1}}$.
The blowoff column increases as the capsule is scaled up.
Without changing the opacity, this increases the optical depth, decreasing the ablation-front temperature and its ablation rate.
With a smaller fraction of the initial shell mass removed, the rocket mass logarithm decreases and larger-scale capsules achieve lower velocities.

Part of the ablation thrust also accelerates the subsonic blowoff between the ablation front and sonic surface.\cite{Harrach1984InertialEffects}
For a given thrust, this blowoff plasma reduces the shell acceleration by the factor $(1+M_b/M_r)^{-1}$, where $M_b$ is its mass.
The effective exhaust velocity is therefore $u_{\rm eff}\simeq u_{s,\rm mom}/(1+M_b/M_r)$, where $u_{s,\rm mom}$ includes the flow and thermal-pressure contributions to the exhaust momentum at the sonic surface.
These contributions are defined in Appendix~\ref{app:rocket_response}.
At larger scale, $M_b$ is smaller relative to the remaining shell, so less of the thrust goes into accelerating the blowoff.
This increases the effective exhaust velocity, partly offsetting the reduced ablation, but the smaller mass logarithm dominates and the shell slows.

\begin{figure*}[tp]
\centering
\includegraphics[width=\textwidth]{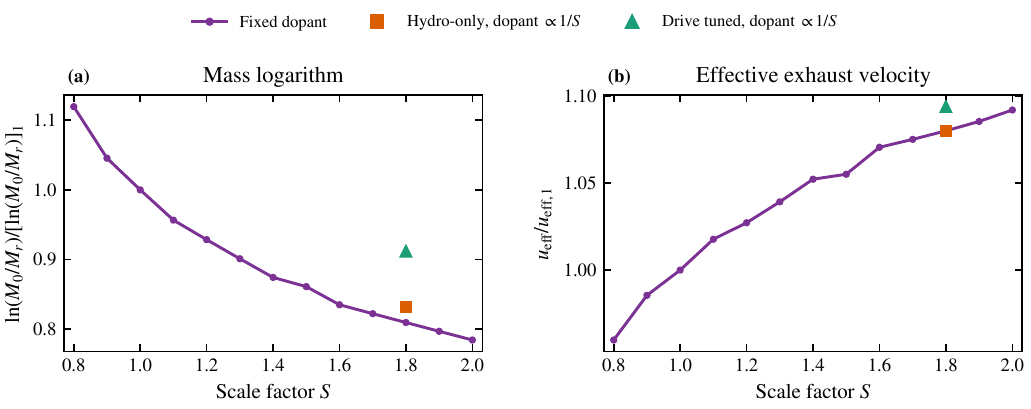}
\caption[Rocket factors controlling the velocity]{(a) Mass logarithm and (b) effective exhaust velocity $u_{\rm eff}=V_{\rm sh}/\ln(M_0/M_r)$, both evaluated at peak fuel velocity and normalized to $S=1$.
Purple curves hold dopant concentration and source amplitude fixed.
Orange squares and green triangles are the hydro-only and drive-tuned $S=1.8$ cases with $1/S$ dopant.
Baseline values are $\ln(M_0/M_r)=2.329$ and $u_{\rm eff}=162.1\;{\rm km\,s^{-1}}$.}
\label{fig:rocket_mechanism}
\end{figure*}

To simplify the analysis of dimensional scaling, we also consider a scan with unchanged dopant concentration and source amplitude.
In this fixed-dopant scan, increasing $S$ from 1 to 1.8 reduces $\ln(M_0/M_r)$ by 19\%, while the effective exhaust velocity increases by 8\% (Fig.~\ref{fig:rocket_mechanism}).
The smaller mass logarithm dominates, and the shell velocity falls by 13\%, from 377 to $330\;{\rm km\,s^{-1}}$.
Reducing the dopant by $1/S$ gives only a small improvement, raising the shell velocity to $339\;{\rm km\,s^{-1}}$.
It increases the mass logarithm by about 3\% with almost no change in effective exhaust velocity.

Increasing the drive then recovers the velocity.
For the $1/S$-dopant capsule at $S=1.8$, the 28.9\% flux increase raises the shell velocity from 339 to $376\;{\rm km\,s^{-1}}$, close to the baseline value.
Relative to $S=1$, the drive-tuned capsule has a 9\% smaller mass logarithm but a 9\% larger effective exhaust velocity.
It therefore recovers the velocity with more retained ablator, as observed in Fig.~\ref{fig:hydroscale_strategy_summary}.
Appendix~\ref{app:rocket_response} tests this momentum balance and uses a model calibrated at $S=1$ to estimate the response to scale and increased drive.

\begin{figure}[tbp]
\centering
\includegraphics[width=\columnwidth]{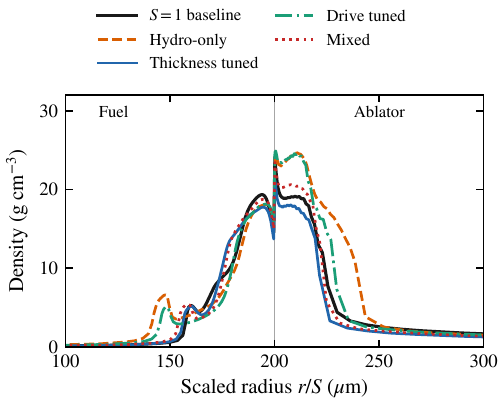}
\caption[Density profiles at a common scaled radius]{Density versus scaled radius when the fuel--ablator interface reaches $R_{\rm fa}/S \simeq200\;\mu$m.
The baseline is $S=1$; all correction strategies are $S=1.8$ with $1/S$ dopant.
The thickness-tuned capsule preserves the baseline shell structure closely while recovering its velocity.}
\label{fig:density_reference}
\end{figure}

Density profiles near peak velocity (Fig.~\ref{fig:density_reference}) show that the hydro-only and drive-tuned capsules have denser shells than the scaled reference due to their increased remaining mass, whereas the thickness-tuned and mixed capsules remain closer to the reference profile.
We use the thickness-tuned correction for the conservative HDC hydro-scale because it recovers the velocity and a nearly scaled capsule density profile without increasing the applied drive.
This case appears to be the most appropriate hydro-scale strategy and is used in comparison to the CH design in the next section.

\begin{figure*}[tp]
\centering
\includegraphics[width=\textwidth]{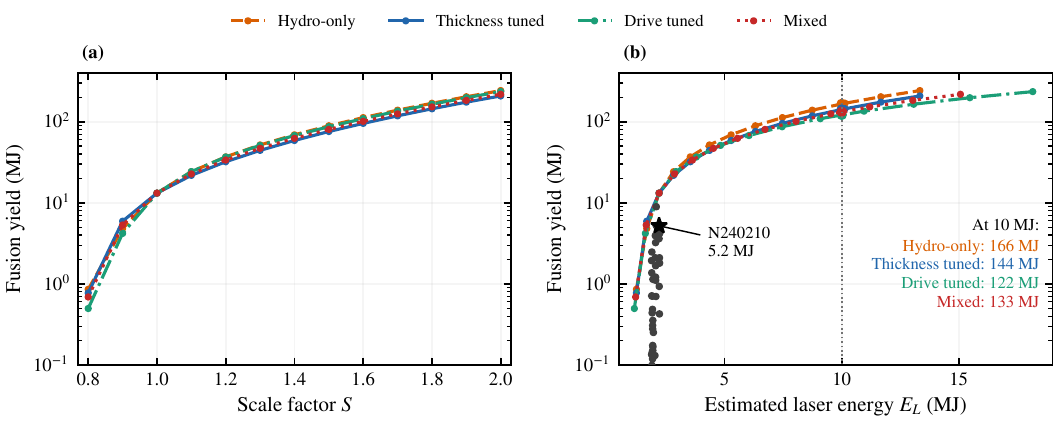}
\caption[Fusion-yield scaling for hydrodynamic corrections]{(a) Fusion yield versus scale factor for the 1D HDC hydrodynamic correction scans.
(b) The same points plotted versus estimated laser energy.
Black points are NIF experiments with the Hybrid-E (three-shock HDC) ignition design; the star marks N240210 (5.2~MJ at 2.2~MJ laser energy).\cite{IndirectDriveICF2022Lawson,2jhg-pclg}
The gray curve in (a) illustrates $Y\propto S^4$ scaling.
The drive-tuned and mixed cases use extra laser energy to correct for the non-scaled capsule opacity, shifting the yield curve to the right, giving less yield for a given laser energy.}
\label{fig:yield_scaling}
\end{figure*}

The yield is proportional to the fuel mass times the burnup fraction, with the former increasing as $S^3$.
The burnup fraction will scale approximately proportional to $S$ when hydro-scaling if $(\rho R)_{\rm fuel}\ll H$, so the yield is expected to grow as $Y\sim S^4$.
The representative $S^4$ curve in Fig.~\ref{fig:yield_scaling}(a) illustrates this scaling.
Weaker ignition at smaller scale and eventual saturation of the burnup fraction can change this scaling.

The correction strategy has only a modest effect on yield at fixed scale, but the additional drive required by the drive-tuned and mixed cases changes the yield at fixed laser energy.
Figure~\ref{fig:yield_scaling} shows both comparisons.
At fixed scale, the fuel mass is the same in all cases and the burnup fraction is also similar.
The slight yield differences follow the remaining ablator mass: the hydro-only and drive-tuned cases retain more ablator, contributing to a higher total fuel-plus-ablator $\rho R$ and better confinement of the burning fuel.

The total laser energy to drive these hydro-scaled implosions is estimated as $E_L = 2.2\,S^{2.6} m_{\rm drive}(S)$ MJ, shown in Fig.~\ref{fig:yield_scaling}(b).
The drive-tuned and mixed corrections use additional drive to recover the velocity.
This shifts the yield curve to higher driver energies.
At 10~MJ of laser energy, the hydro-only scaling gives the most yield (166~MJ) and the drive-tuned the least (122~MJ), with the thickness-tuned and mixed corrections in between (144 and 133~MJ, respectively).

\begin{figure*}[tp]
\centering
\includegraphics[width=\textwidth]{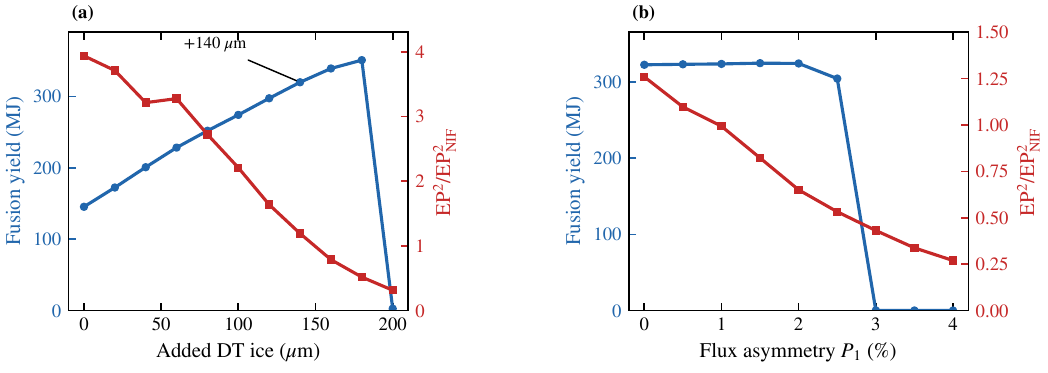}
\caption[Conservative thick-fuel HDC extension]{(a) 1D yield (blue) and normalized no-alpha $\mathrm{EP}^2$ (red) versus added DT ice.
(b) Two-dimensional yield (blue) and normalized no-alpha $\mathrm{EP}^2$ (red) versus imposed $P_1$ for the selected $+140~\mu{\rm m}$ case.
Added ice raises the yield but lowers the no-alpha margin, and the selected point gives about 320~MJ while staying above the NIF reference metric.}
\label{fig:hydroscale}
\end{figure*}

The thickness-tuned $S=1.8$ hydro-scaled result gives 144~MJ and $\mathrm{EP}^2=2912\;{\rm MJ\,Gbar^2}$ at 10~MJ of laser energy, about twice the 1D NIF GLC margin at 2.2~MJ.
The extra no-alpha margin can be traded for increased fuel mass and yield by thickening the DT ice above the hydro-scaled value and re-tuning the shocks.
Figure~\ref{fig:hydroscale}(a) shows that the predicted yield rises from 144~MJ to a peak at 350~MJ with an extra 180 $\mu{\rm m}$ of fuel, but at 200 $\mu{\rm m}$ the implosion fails to ignite.
The extra fuel mass causes the capsule to slow, lowering the no-alpha-deposition $\mathrm{EP}^2$.
This velocity drop comes from two effects: the extra payload mass of the fuel and the longer pulse required for proper shock timing.
The longer foot and second epoch of the pulse put the ablation front at a smaller radius by the beginning of peak power, causing the capsule to absorb less energy.
These thicker fuel layers introduce symmetry risk, though they could be manageable at a facility with greater flexibility in the fraction of laser power assigned to the inner cones.

With the 180 $\mu{\rm m}$ point on the ignition cliff, a safer design is the 140 $\mu{\rm m}$ case, which has a 1D $\mathrm{EP}^2$ greater than the present NIF value.
When this design is assessed in two dimensions with typical roughness, a fill-tube jet, and imposed mode-1 flux asymmetry, Fig.~\ref{fig:hydroscale}(b) shows that the yield remains close to the 1D value through a 2.5\% $P_1$ perturbation, while a 3\% $P_1$ quenches ignition.\cite{Hurricane2024EnergyPrinciples, Johnson2026LowModeRobustness}
This shows a potential experimental sequence for a 10~MJ facility: the starting hydro-scaled experiments should have robust hot-spot margin, giving 144~MJ of fusion yield.
Follow-on experiments can explore a single-parameter variation, thicker ice in this case, which moves the design toward higher yield with lower $\mathrm{EP}^2$ and tighter symmetry requirements.

\section{Large-capsule CH designs}

Thickening the fuel layer is one path toward increased performance, but a faster route is through larger-radius capsules.
A larger hohlraum is also typically required to accommodate the larger capsule, giving the necessary channel width for laser propagation and volume for ablator blowoff.
At fixed laser energy, the added wall area from the larger hohlraum will lower the available radiation temperature.\cite{RosenHammer2005WallLoss,Meezan2010HohlraumEnergetics,Town2011HohlraumEnergetics}
We therefore use CH for this scan because its lower albedo couples more efficiently than pure diamond in these cooler hohlraums, consistent with prior NIF ablator comparisons.\cite{Kritcher2018,Clark2018AblatorCapsulePhysics,Landen2024}
The capsule radius, hohlraum scale, fuel thickness, picket, and peak power are then varied together to test how much fuel can be added while keeping the implosion close to NIF-like ignition metrics.
The same larger-fuel-mass search could also be carried out with HDC or less-tested ablators like Be or B$_4$C, but CH gives a favorable starting point for the cooler, larger-hohlraum regime and familiarity from past NIF experience.

\begin{figure}[t]
\centering
\includegraphics[width=\columnwidth,keepaspectratio]{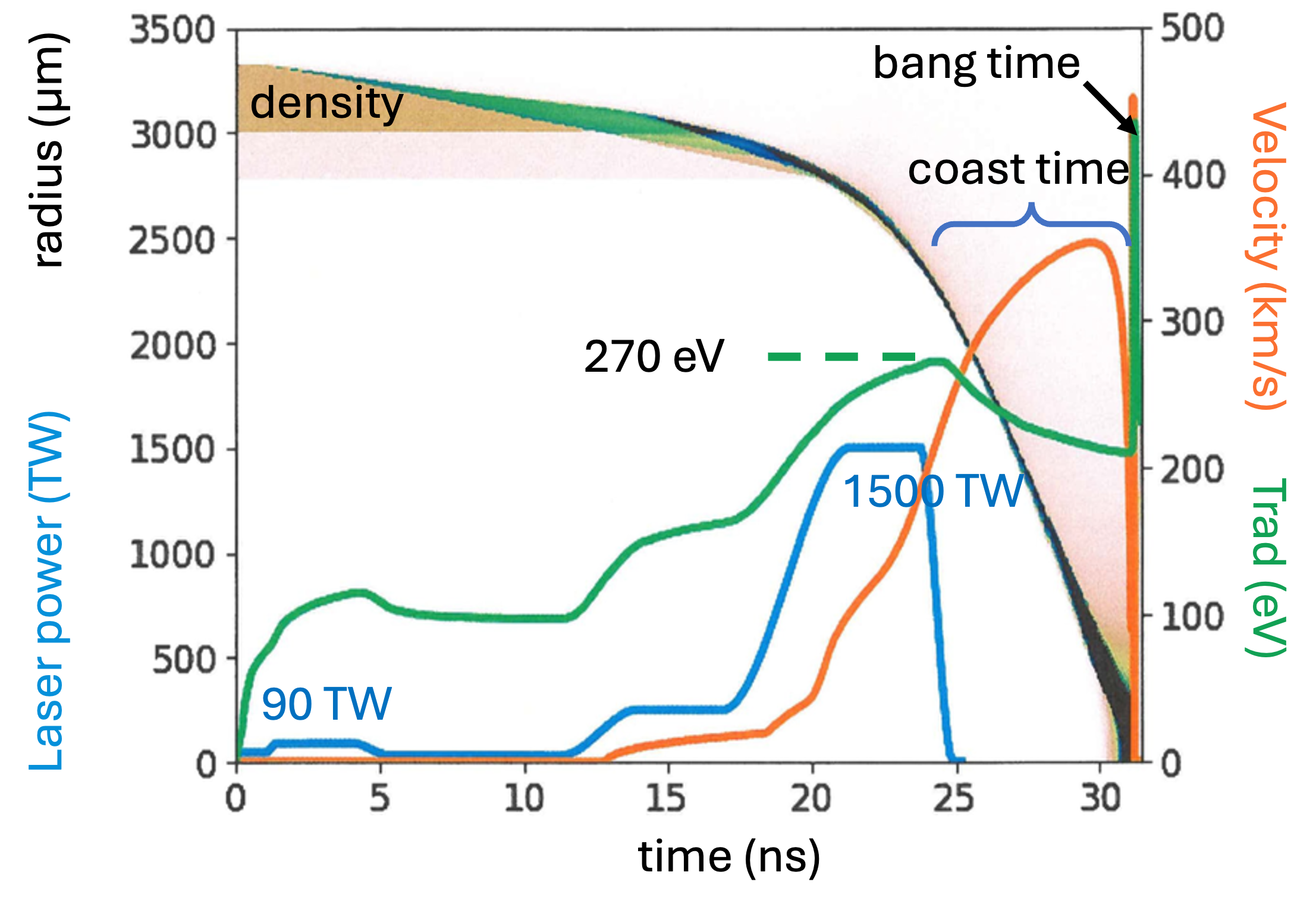}
\caption[1D large-CH reference point]{Laser power (blue), radiation temperature (green), shell-density trajectory (shading), and implosion velocity (orange) for the 3~mm inner-radius CH reference design.
The design assembles much more fuel than the hydro-scaled HDC point, but the laser turns off well before bang time, giving a long coast interval.}
\label{fig:ch_1d}
\end{figure}

The starting point for this CH design is shown in Fig.~\ref{fig:ch_1d} and Table~\ref{tab:comparison}.
The design uses a 3~mm inner-radius capsule with a case-to-capsule (hohlraum radius/capsule radius) ratio of 2.4.
The three-shock pulse puts the fuel on an adiabat of 2.2.
This capsule contains $4.4\times$ the DT fuel mass of the hydro-scaled HDC design.
It accelerates to 353~km\,s$^{-1}$ and converges to $\rho R = 2.5~\mathrm{g\,cm^{-2}}$ with $\mathrm{EP}^2 = 2.2\times$ the recent 2.2~MJ NIF reference.
In 1D simulations this point gives about 600~MJ.
The velocity history shown in Fig.~\ref{fig:ch_1d} shows a significant aspect of these larger-capsule designs: they take a long time to start moving and are still at a larger radius when the laser turns off.
In this case, the capsule is at $R\sim2200\;\mu{\rm m}$ at the end of the laser pulse, with the internal hohlraum drive cooling from 270~eV to 210~eV by bang time.
The long peak-power phase heats the hohlraum wall, which continues to re-emit x rays as it cools after laser turnoff.\cite{Baker2023BurningPlasma}
As the velocity history shows, the capsule is still absorbing energy from this warm hohlraum, accelerating from 220~km\,s$^{-1}$ at the peak of the drive to a final velocity of 353~km\,s$^{-1}$.
This improves the coupled efficiency, reaching 28\% in this design compared with $\sim$10\% for ignition designs on NIF.\cite{Ping2019EnhancedCoupling}

The period between laser turnoff and bang time is called the coast time.\cite{Hurricane2017}
A strategy on NIF has been to minimize this period by keeping the ablation pressure high late in time to improve stagnation pressure.
A 10~MJ driver can afford a longer coast time and still retain a healthy $\mathrm{EP}^2$.
The hydro-scaled comparison metrics are also shown in Table~\ref{tab:comparison}.
This comparison shows the benefit of going to larger capsules (600~MJ versus 144~MJ), along with the risks: longer coast time, smaller case-to-capsule ratio, and lower velocity.
The adiabat of this starting point (2.2) is higher than in the low-foot plastic designs (1.4--1.7)\cite{Clark2016LowHighFoot3D} but is still lower than the HDC hydro-scale value (2.6); picket-driven changes to adiabat are explored next.

\begin{table}[t]
\caption[Representative 10~MJ design points]{Representative 10~MJ design points comparing the large-capsule CH branch and the $S=1.8$ hydro-scaled HDC.}
\label{tab:comparison}
\begin{tabular}{@{}lcc@{}}
\hline
Quantity & CH large-scale & HDC hydro-scale \\
\hline
Capsule inner radius (mm) & 3.0 & 1.9 \\
$R_{\mathrm{hohl}}/R_{\mathrm{caps}}$ & 2.4 & 2.85 \\
Absorbed energy (MJ) & 2.8 & 1.1 \\
Velocity (km\,s$^{-1}$) & 353 & 394 \\
Adiabat & 2.2 & 2.6 \\
$\mathrm{EP}^2/\mathrm{N240210}$ & 2.2 & 3.9 \\
$\rho R$ (g\,cm$^{-2}$) & 2.5 & 2.35 \\
Coast time (ns) & 6.9 & 1.8 \\
Yield (MJ) & 600 & 144 \\
\hline
\end{tabular}
\end{table}

\begin{figure*}[p]
\centering
\includegraphics[width=0.85\textwidth,height=0.87\textheight,keepaspectratio]{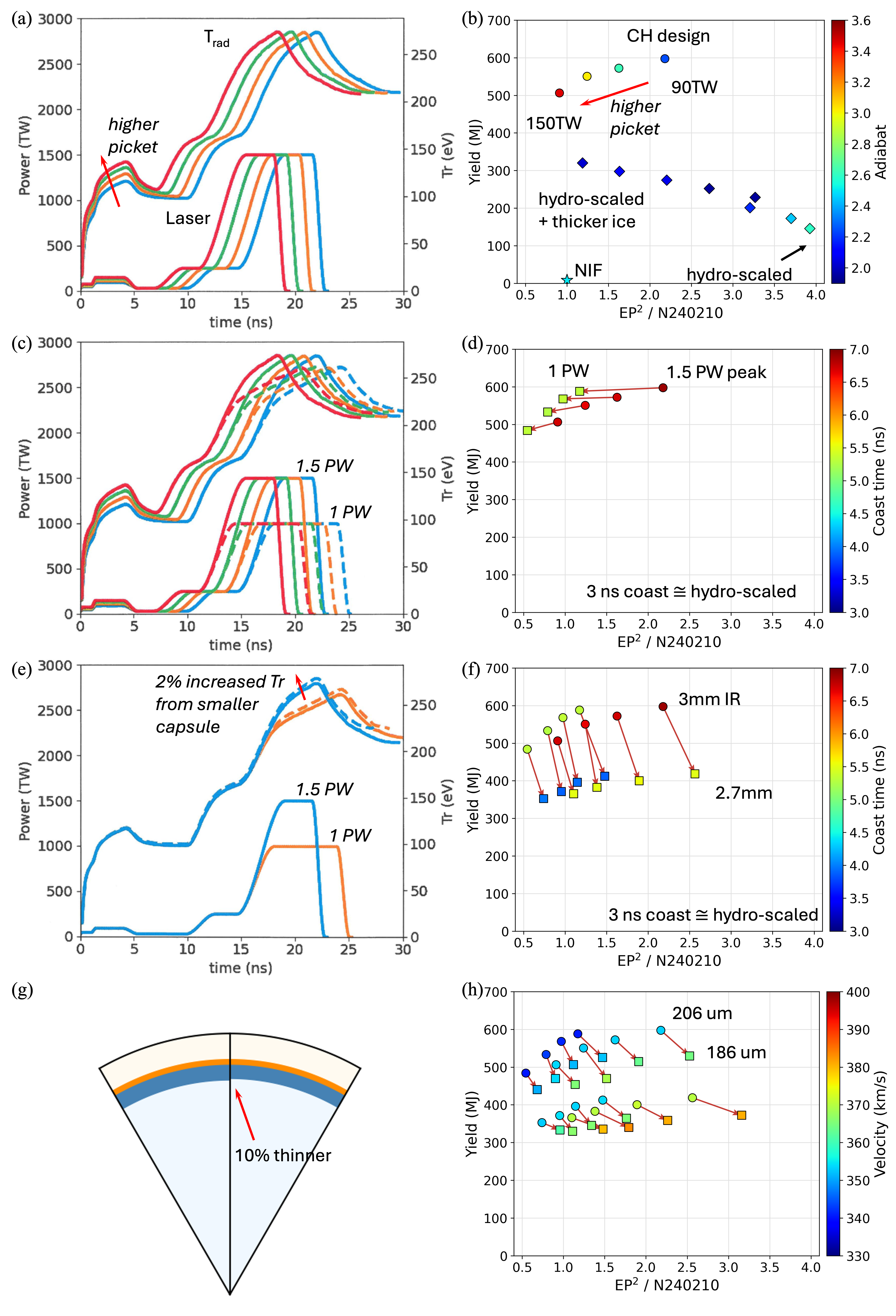}
\caption[CH yield and hot-spot-margin]{CH yield and hot-spot-margin trade-offs.
(a,b) Increasing the picket from 90~TW (blue) to 150~TW (red) raises the adiabat but lowers yield and $\mathrm{EP}^2/\mathrm{N240210}$; point color in (b) gives the adiabat.
(c,d) Reducing peak power from 1.5~PW (solid) to 1.0~PW (dashed) extends the pulse and shortens the coast but lowers the no-alpha margin; point color in (d) gives coast time.
(e,f) A 10\% smaller capsule at fixed hohlraum scale raises $T_{\rm r}$ by about 2\% and shortens the coast but gives up fuel mass and yield; point color in (f) gives coast time.
(g) Schematic of the fuel-layer reduction.
(h) Reducing the DT ice thickness raises velocity and improves $\mathrm{EP}^2$, but the lower fuel mass reduces yield; point color gives velocity.}
\label{fig:y_ep2}
\end{figure*}

The first lever we test in the CH design is the picket strength.
Figure~\ref{fig:y_ep2}(a) shows a range of picket powers from 90~TW to 150~TW.
With these stronger pickets, the second and third shocks must be launched earlier, resulting in a shorter laser pulse that may be more amenable to symmetry control.
The performance versus hot-spot robustness space is shown in Fig.~\ref{fig:y_ep2}(b).
The bottom of the figure shows the current NIF performance, along with how this design would hydro-scale and perform with thicker ice, as discussed in the previous section.
The higher picket brings the adiabat to the HDC level and above, reducing the convergence ratio and susceptibility to instability growth.
This comes at the cost of decreased performance and hot-spot margin.
Increasing the picket from 90 to 150~TW raises the adiabat from 2.24 to 3.46 while the yield falls from 597 to 506~MJ and $\mathrm{EP}^2/\mathrm{N240210}$ falls from 2.19 to 0.91.

The most direct way to shorten the coast time is to keep driving the implosion longer in time.
At fixed laser energy this requires extending the pulse and reducing the peak power.
Figure~\ref{fig:y_ep2}(c,d) compares the 1.5~PW cases with 1.0~PW of peak laser power.
This lowered laser intensity can reduce late-time laser-plasma instability risk, but it also lowers the implosion velocity and no-alpha margin.
For the 90~TW picket, reducing the peak power from 1.5 to 1.0~PW shortens the coast time from 6.89 to 5.32~ns, but lowers the velocity from 353 to 340~km\,s$^{-1}$ and lowers $\mathrm{EP}^2/\mathrm{N240210}$ from 2.19 to 1.18.
The yield falls only modestly from 597 to 588~MJ, reflecting that these cases have similar total $\rho R$ and the same fuel mass.
The cases with an increased picket end up with an $\mathrm{EP}^2$ lower than NIF.
Future pulse shapes could start the laser peak at 1.5~PW when the capsule is most sensitive to absorbing energy, then ramp down to lower power later in the pulse to stretch the drive and reduce coast time.\cite{Kritcher2022LawsonDesign}
The $3\times$ larger capsule in this design implies a 3~ns coast would be hydrodynamically equivalent, so further reductions in coast time can be considered.
Targeting an equivalent coast time may not be necessary, however.
Longer coast times will reduce the ablation pressure and thereby reduce the hot-spot pressure, but this is compensated by the larger hot-spot volume and energy.
Thus targeting a specific $\mathrm{EP}^2$ can effectively trade off coast time for scale.
The time scale required for the ablation-front pressure to couple to the hot-spot pressure may also be longer when the fuel thickness is increased.
These relations need further study and testing on NIF.

Reducing the capsule radius at fixed hohlraum scale reduces several risks.
The larger case-to-capsule ratio gives improved low-mode smoothing, the smaller capsule implodes earlier (less coast), and the lower capsule absorption raises the radiation temperature by about 2\%.
Figure~\ref{fig:y_ep2}(e,f) shows the effect of applying a 10\% capsule reduction to the picket and peak-power scans.
For the 90~TW, 1.5~PW case, the 10\% capsule reduction lowers the yield from 597 to 419~MJ due to the reduced fuel mass, but raises $\mathrm{EP}^2/\mathrm{N240210}$ from 2.19 to 2.57, increases the velocity from 353 to 370~km\,s$^{-1}$, and shortens the coast time from 6.89 to 5.49~ns.
The cases with the 1~PW peak power now have 3.7--3.9~ns of coast time.
This moves toward the $\sim$1~ns NIF hydro-scaled coast time with a capsule $\sim$2.6$\times$ larger in radius than the NIF design.

A final way to reduce risk in these designs is to decrease the fuel-layer thickness.
This raises the implosion velocity by reducing the fuel payload and shortening the laser pulse, which lets the laser reach peak power earlier with less ablated material in the hohlraum.
For the same 90~TW, 1.5~PW full-scale design, a 10\% thinner fuel layer raises the velocity from 353 to 364~km\,s$^{-1}$ and raises $\mathrm{EP}^2/\mathrm{N240210}$ from 2.19 to 2.53, but lowers the yield from 597 to 530~MJ.
Figure~\ref{fig:y_ep2}(h) shows that this velocity and margin improvement occurs for many cases, but the lower fuel mass reduces the total yield.

\section{Stability, symmetry, and implosion control}

\begin{figure}
  \centering
\includegraphics[width=0.75\columnwidth,keepaspectratio]{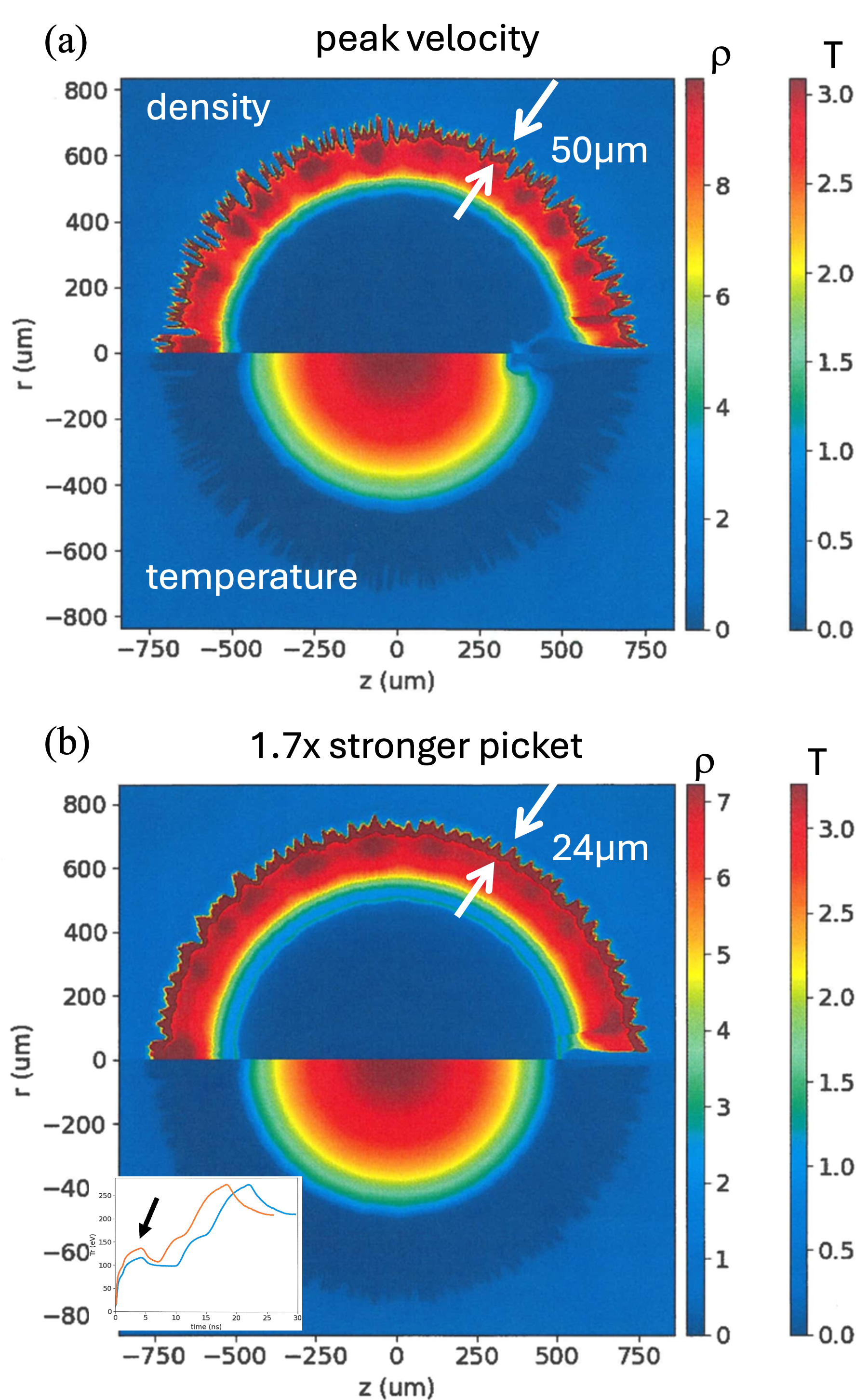}
\caption[Ablation-front growth and picket-strength control]{(a) Ablation-front growth for the baseline 3~mm CH design at peak velocity.
(b) The 150~TW picket, 1.7 times the baseline picket power, reduces the calculated growth by about a factor of 2 while giving up hot-spot margin.
The inset compares the radiation-temperature histories.}
\label{fig:stability}
\end{figure}

The baseline 3~mm CH design reaches high 1D yield, but it also shows about 50 $\mu$m rms of ablation-front growth by peak velocity in the HYDRA calculations, as seen in Fig.~\ref{fig:stability}(a).
This level of ablation-front growth would be detrimental on NIF, but the larger scale and thicker ice layer give $\sim$150~$\mu{\rm m}$ of standoff between the ablation front and the interior of the fuel at peak velocity.
This provides a buffer against increased ablation-front growth injecting mix into the hot spot.
Despite this buffer, it is still useful to have a lever to reduce mixing if hydrodynamic growth is worse than modeled here or if larger-scale capsules have rougher surface conditions.
As discussed in the last section, increasing the strength of the picket is effective at reducing ablation-front growth, as demonstrated in CH experiments on NIF.\cite{Dittrich2014HighFoot,Peterson2015HydrodynamicGrowth,Clark2014PulseShapeSurvey,Clark2016LowHighFoot3D,Smalyuk2017LowHighFoot}
Figure~\ref{fig:stability}(b) shows that the 150~TW picket design reduces the ablation-front growth by 2$\times$.
This control gives NGHED experiments a way to trade yield for stability margin if the measured growth is worse than predicted.

\begin{figure}
\centering
\includegraphics[width=\columnwidth,keepaspectratio]{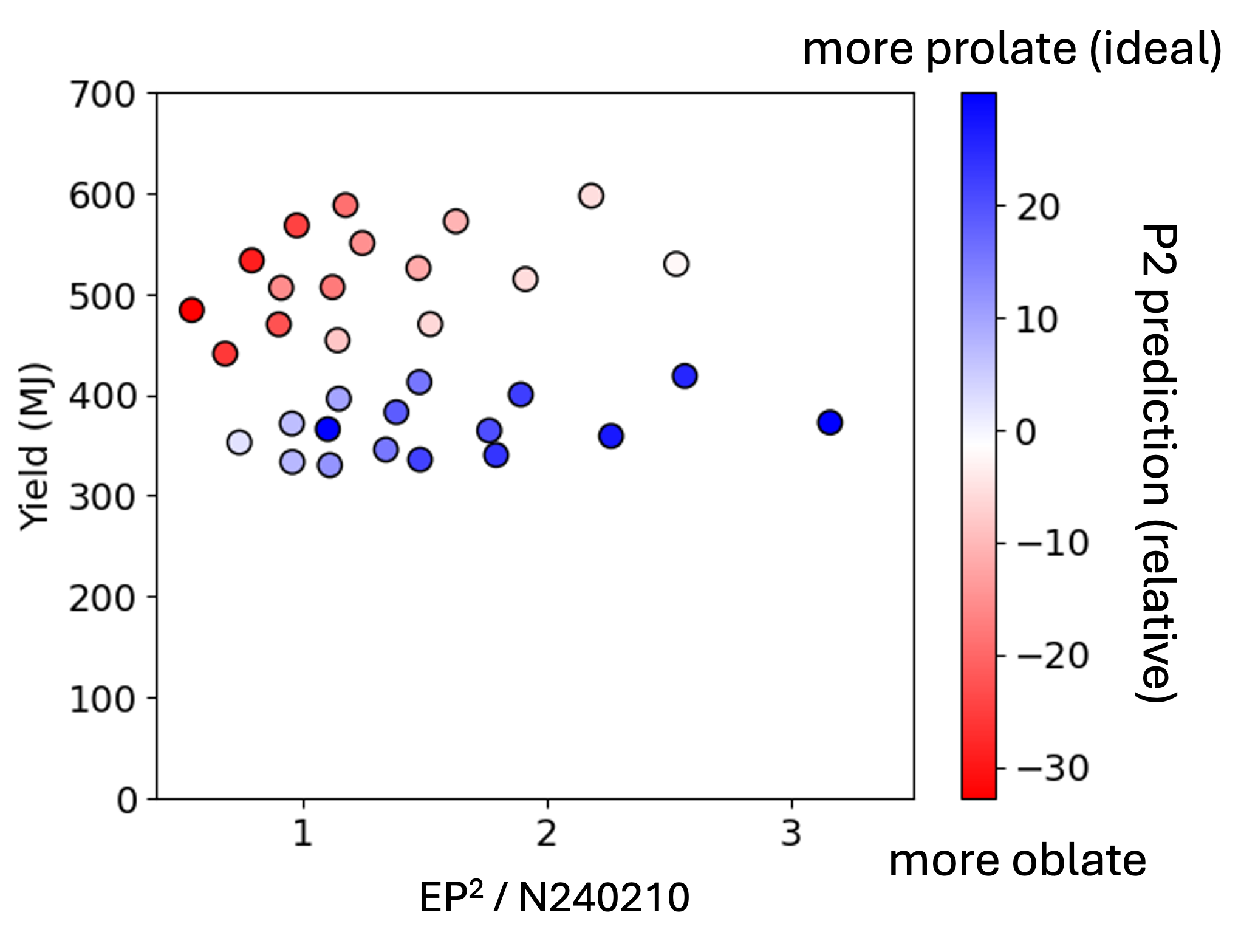}
\caption[Late-time $P_2$ symmetry-risk map]{Yield and $\mathrm{EP}^2$/N240210 for the CH design set, colored by the semi-analytic mode-2 ranking.
The highest-yield points sit on the more oblate side of the model, suggesting they require tighter cone-fraction and hohlraum-evolution control.}
\label{fig:p2_risk}
\end{figure}

Late-time symmetry is the other risk axis that needs consideration in these larger-scale designs.
The semi-analytic NIF symmetry model developed by Callahan \emph{et al.}\cite{Callahan2018SymmetricHohlraumDrive,Ralph2018} is used here as a relative ranking of late-time $P_2$ control, not as an absolute prediction of the final hot-spot shape.
The main symmetry challenge on NIF is driven by high polar angle laser beams (``outers'') launching a high-$Z$ bubble from the hohlraum wall that can impede inner-beam propagation and drive the implosion toward negative $P_2$.\cite{Meezan2010HohlraumEnergetics}
Callahan \emph{et al.} find that the hot-spot Legendre shape correlates with $\sqrt{E_{\rm picket}/(A_{\rm outer}\rho_{\rm fill})}\tau r_{\rm cap}/R_{\rm hohl}^2$, where $E_{\rm picket}/A_{\rm outer}$ is the energy in the picket divided by its area on the wall, $\rho_{\rm fill}$ is the hohlraum gas fill (0.3~mg/cm$^3$ is used here, as in the HDC experiments), $\tau$ is the pulse length, and $r_{\rm cap}$ and $R_{\rm hohl}$ are the capsule and hohlraum radii.
Figure~\ref{fig:p2_risk} shows that many of the highest-yield designs also move into the more symmetry-challenged part of the space.\cite{Robey2018,Izumi2021LowModeSymmetry}
This result does not rule out the higher-yield designs, but it identifies which ones lean hardest on the symmetry control a next-generation facility would have to provide.

\begin{figure}
\centering
\includegraphics[width=0.85\columnwidth,keepaspectratio]{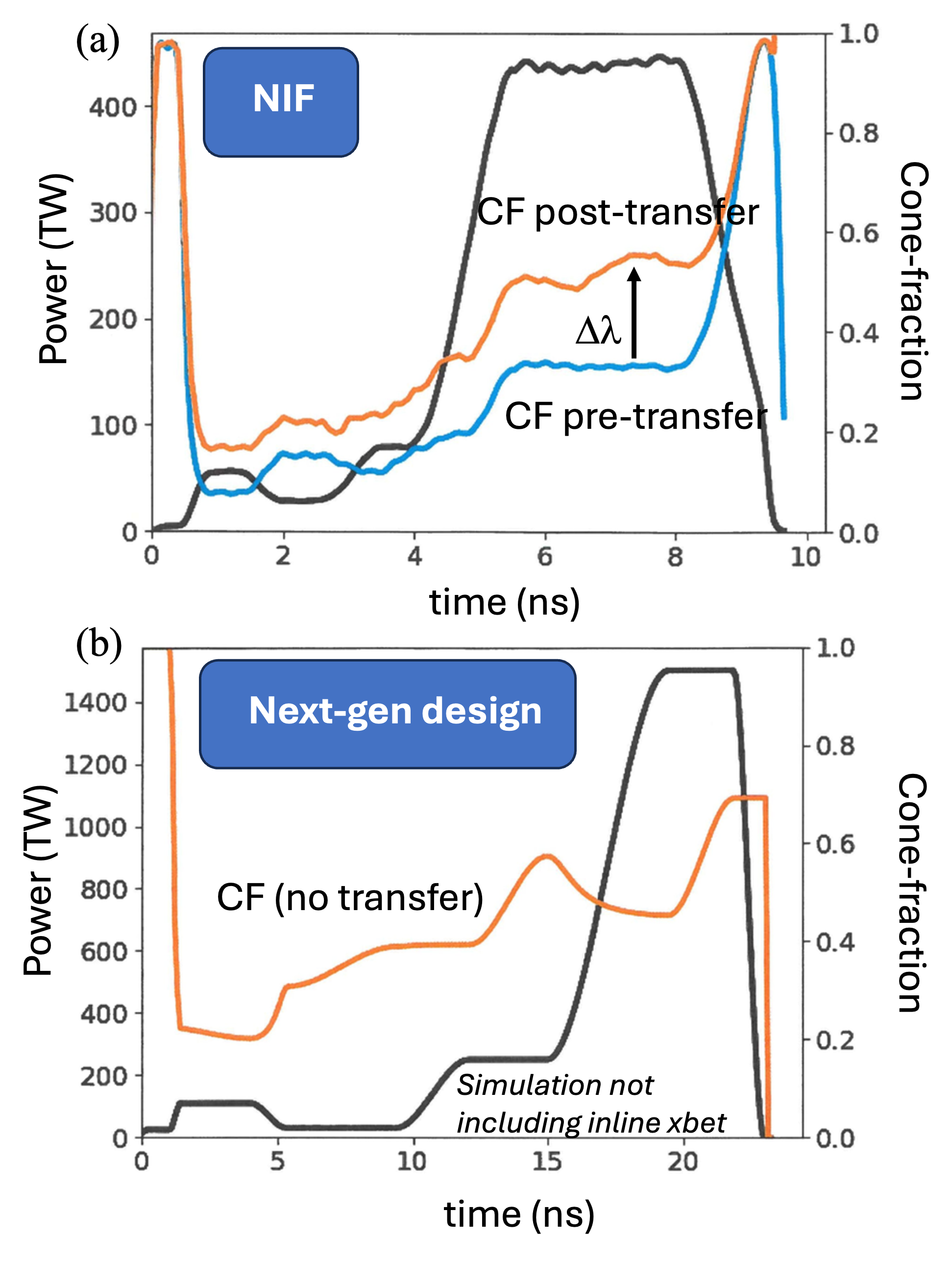}
\caption[Cone-fraction programming comparison]{(a) NIF laser power (black) and the pre-transfer (blue) and post-transfer (orange) cone fractions with wavelength detuning.
(b) Laser power (black) and prescribed cone fraction (orange) for the CH pulse.
The required control remains NIF-like, but a future laser may be able to provide it with less reliance on inline CBET.}
\label{fig:cone_fraction}
\end{figure}

On NIF, symmetry is partially controlled by varying the cone fraction (the ratio of ``inner'' laser power to total laser power).
NIF was built with a cone fraction of 1/3, but this does not deliver enough power to the waist of the hohlraum.
To overcome this, the inner and outer laser beams are detuned in wavelength by $\delta\lambda\sim 1$--$4\;\text{\AA}$; where the beams overlap near the LEH, the detuning drives an ion-acoustic wave that scatters power from the outer cones into the inner cones.\cite{Michel2010CBETSymmetry,Kritcher2018LowGasCBET,Strozzi2017}
Figure~\ref{fig:cone_fraction}(a) shows the result of this CBET as an effective cone fraction after transfer.
The aggressive next-generation design (90~TW picket, 1.5~PW peak power, 3~mm capsule with 206~$\mu{\rm m}$ of ice thickness) in Fig.~\ref{fig:cone_fraction}(b) requires a similar delivered cone fraction to keep the implosion symmetric.
This cone fraction could be provided by building the facility with a higher native cone fraction ($\sim$0.5) and relying on a smaller $\delta\lambda$.

\begin{figure}
\centering
\includegraphics[width=\columnwidth,keepaspectratio]{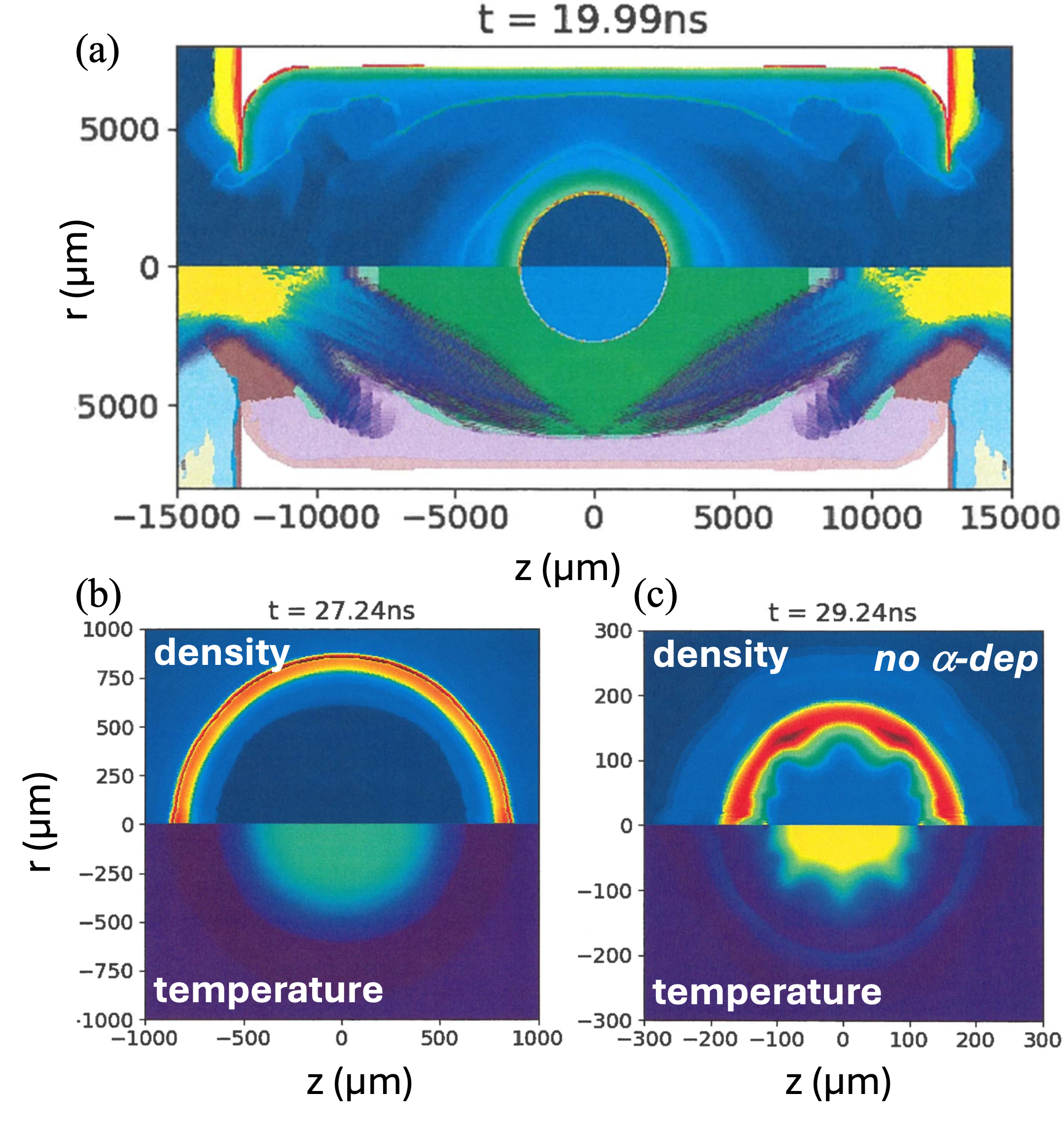}
\caption[Two-dimensional plasma conditions for the large-CH design]{(a) Hohlraum plasma conditions near 20~ns for the large-CH design, showing density (top) and material and laser intensity (bottom).
(b,c) Capsule density and temperature before and near no-alpha stagnation.
The implosion remains nearly round in this calculation with the cone-fraction history shown in Fig.~\ref{fig:cone_fraction}.}
\label{fig:plasma}
\end{figure}

With the imposed power balance, the CH implosion remains nearly round near stagnation, where only about 2\% of the peak fuel kinetic energy remains as residual kinetic energy; the near-stagnation density and temperature are shown in Fig.~\ref{fig:plasma}(c).
This suggests that the smaller case-to-capsule ratio and longer coast do not preclude symmetry control.
The boundary between acceptable and unacceptable symmetry, however, still has to be set by experiments.
This is why the design levers that enable more favorable symmetry, discussed in the last section, are valuable to have available.

\section{Performance versus risk and implications for NIF}

\begin{figure}
\centering
\includegraphics[width=\columnwidth,height=0.45\textheight,keepaspectratio]{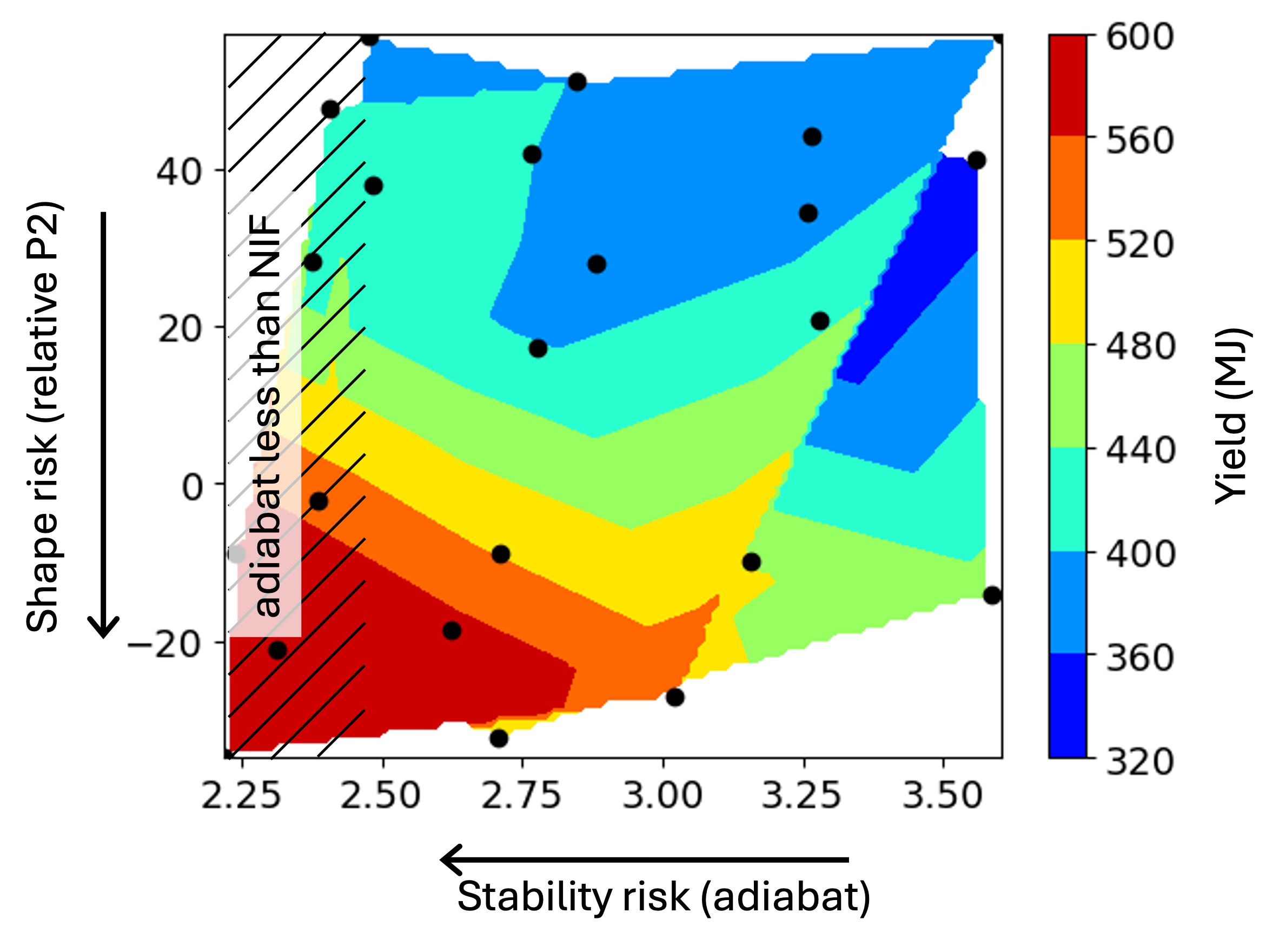}
\caption[Integrated performance-risk map]{Semi-analytic $P_2$ symmetry metric versus fuel adiabat for the CH design set, with contours of 1D yield (MJ).
Designs with less $\mathrm{EP}^2$ margin than N240210 are removed, and the hatched region marks adiabats below the NIF ignition point.
The 500--600~MJ region occurs where the symmetry and stability risks are largest; moving toward higher adiabat and more prolate $P_2$ gives up yield for margin.}
\label{fig:riskmap}
\end{figure}

The highest-yield CH points sit where both the symmetry and stability risk are highest.
Figure~\ref{fig:riskmap} organizes the CH design set by symmetry risk (the semi-analytic $P_2$ metric) and stability risk (adiabat).
For this figure, designs that do not have more margin ($\mathrm{EP}^2$) than NIF are removed.
After this cut, the remaining CH scan spans 330--597~MJ in yield, adiabat 2.22--3.60, coast time 3.75--6.89~ns, and velocity 341--383~km\,s$^{-1}$.
The 1D yield rises toward lower adiabat and more oblate predicted $P_2$, reaching the 500--600~MJ region in the most aggressive corner of the map.
Moving away from that corner lowers the predicted yield, but it moves the capsule toward adiabats whose growth behavior has been tested on NIF and toward predicted symmetry that is easier to control.
A broad set of points near 350--450~MJ therefore may be feasible with more moderate risk.

Experiments on NIF can be used to narrow these risks before a facility decision is needed.
While NIF experiments with $\le$1~ns of coast time perform best, it is not clear whether that reflects physics missing from the simulations or an optimum set by a 2~MJ laser.
Focused NIF experiments can test longer-coast predictability by measuring whether the capsule decompresses and whether the drive couples as expected.
These experiments can use existing radiography platforms\cite{Rygg2014Radiography,Hall2019CrystalBacklighter,Hall2024MixMeasurement} to infer the density near peak compression after the laser has turned off.
Measurements of bang time and the neutron down-scattered ratio (DSR) of implosions with a dudded fuel layer\cite{Edwards2011ExperimentalPlan,Christopherson2024DuddedFuel} will also inform drive coupling and compression from excess coast time.
Symmetry control with larger capsules and reduced case-to-capsule ratio will also need to be assessed.
It is likely that NIF will be limited in controlling much larger capsules than the current ignition design due to the laser's 1/3 cone fraction, but these types of experiments can test predictions of inner-beam propagation, either by using thin-wall imaging to look at the Marshak wave's propagation through the waist of the hohlraum, or by designing a subscale implosion that can use 1/2 cone fraction and stay within NIF's power limits.
Hydrodynamic-instability growth can be tested with longer coast time using the hydro-growth radiography (HGR) platform,\cite{Raman2014InFlightRadiography,Smalyuk2014HydroMix,Smalyuk2018AlternateSupports,Do2026DriveDesignGrowth} or by measuring whether a thicker fuel layer buffers increased ablation-front growth.
Experiments like these would help locate the acceptable-risk boundary within the 330--600~MJ range mapped in Fig.~\ref{fig:riskmap}.

\section{Conclusions}

Scaling present NIF ignition designs to a 10~MJ indirect-drive facility gives a conservative path to high yield near 144~MJ once the hohlraum energetics and ablator opacity correction are included.
Adding DT fuel above the hydro-scaled level raises the 1D yield to about 320~MJ while keeping $\mathrm{EP}^2$ above the N240210 no-alpha reference.
This strategy walks from conservative to modest risk with a single-parameter variation, keeping hohlraum and capsule physics similar to those demonstrated on NIF, but increasing performance at the cost of hot-spot margin and symmetry control.

The larger-capsule CH designs show that the ceiling of a next-generation facility is higher, possibly $\sim$600~MJ.
A 3~mm inner-radius CH capsule in a larger, cooler hohlraum gives up to 600~MJ in calculations, with $\mathrm{EP}^2$ still above the NIF reference.
That design reaches this yield by assembling more fuel at lower velocity, which extends the coast time to 6.9~ns.
Design scans in picket strength, peak power, capsule scale, and fuel thickness show that this risk can be reduced.
NIF experiments in the coming years will be necessary to narrow the uncertainty in the expected performance.

\appendix
\section{Ablation and momentum coupling under hydrodynamic scaling}
\label{app:rocket_response}

Here we show how a simple rocket model that includes blowoff momentum accounts for the approximate velocity trend under hydro-scaling.
We first estimate how the capsule albedo changes the ablation rate, then test the momentum balance using simulated blowoff histories.
Finally, we calibrate the model at $S=1$ and calculate its response to increased scale and drive.
The simulations span $0.8\leq S\leq2$, with capsule dimensions and pulse duration scaled by $S$.
Unless otherwise stated, dopant concentration and source amplitude are held fixed.

\subsection{Ablation rate and capsule albedo}

The larger blowoff column at increased scale shields the dense ablation front from the applied radiation.
For optically thick blowoff, we estimate the absorbed fraction from the capsule albedo, $A_{\rm cap}$, and take the ablation-front electron temperature $T_{\rm af}$ proportional to the fourth root of the heating flux:
\begin{equation}
 1-A_{\rm cap}\sim(\kappa_{\rm eff}\Sigma_b)^{-1/2},\qquad
 T_{\rm af}\propto T_{r,\rm src}(1-A_{\rm cap})^{1/4}.
 \label{app:eq:heating_closure}
\end{equation}
Here $\Sigma_b$ is the total blowoff areal density, $\kappa_{\rm eff}$ is its effective opacity, and $T_{r,\rm src}$ is the applied radiation temperature.
Under ideal hydro-scaling, $\Sigma_b$ would increase as $S$.
If $\kappa_{\rm eff}$ could be reduced by $1/S$, the optical depth and albedo would remain unchanged, preserving the ablation heating and the hydrodynamic similarity.
This motivates reducing the dopant concentration by $1/S$, although the carbon opacity cannot be reduced in the same way.

For this estimate we adopt $\kappa\propto T^{-5}$ opacity scaling by combining the carbon K-shell bound-free cross section ($(h\nu)^{-7/2}$) and residual K-shell occupancy fraction ($T_e^{-3/2}$).
The temperature is evaluated at the geometric mean of the source and ablation-front temperatures, giving $\kappa_{\rm eff}\propto(T_{r,\rm src}T_{\rm af})^{-5/2}$.
The heating flux is proportional to $T_{\rm af}^4$ and the energy needed per unit ablated mass is taken proportional to $T_{\rm af}$, giving an ablation rate per unit area $j\propto T_{\rm af}^3$.
Over a pulse duration proportional to $S$, the accumulated column is then $\Sigma_b\propto S T_{\rm af}^3$.
Substituting in Eq.~\eqref{app:eq:heating_closure} gives
\begin{equation}
 \frac{T_{\rm af}(S,\tau)}{T_{\rm af}(1,\tau)}\sim
 \left[\frac{T_{r,\rm src}(S,\tau)}{T_{r,\rm src}(1,\tau)}\right]^{21/17}
 S^{-2/17},\qquad \tau=t/S.
 \label{eq:rocket_heating_estimate}
\end{equation}
At fixed source temperature, $j\propto S^{-6/17}$ while $\Sigma_b\propto S^{11/17}$.
Thus the longer pulse builds a larger shielding column even though the ablation rate per unit area is lower.

\begin{figure*}[t]
\centering
\includegraphics[width=\textwidth]{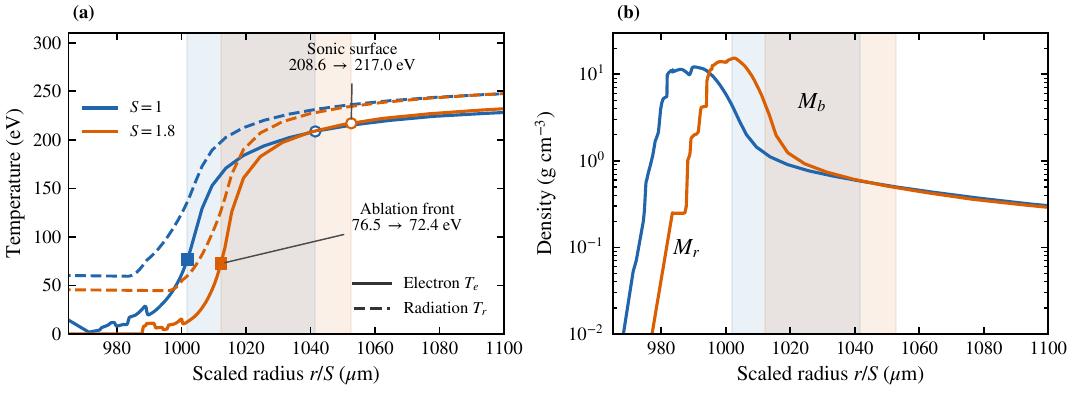}
\caption[Ablation front and sonic temperatures]{(a) Electron and radiation temperature and (b) density at $t/S=6$ ns for fixed-dopant $S=1$ (blue) and $S=1.8$ (orange).
Squares mark the ablation front and circles the sonic surface; shading identifies the subsonic blowoff mass $M_b$.
The remaining shell mass $M_r$ lies inside the ablation front.
The ablation front is the outer crossing of $\rho=\rho_{\max,\rm abl}(S=1,t/S)/e$, using the same threshold for both cases.
The sonic surface is the first outward crossing at which the flow relative to the moving ablation front reaches the local sound speed.}
\label{fig:rocket_profiles}
\end{figure*}

Figure~\ref{fig:rocket_profiles} shows that increasing scale cools the ablation front while the decreased convergence moves the sonic surface outward into hotter plasma.
At $t/S=6$ ns, the ablation-front temperature $T_{\rm af}$ falls from 76.5~eV at $S=1$ to 72.4~eV at $S=1.8$, consistent with reduced heating and ablation per unit area.
Using the $S=1$ value, Eq.~\eqref{eq:rocket_heating_estimate} predicts an ablation-front temperature of 71.4~eV at $S=1.8$ (see Fig.~\ref{fig:rocket_temperature_inertia}(a)).

The sonic temperature $T_s$ rises from 208.6 to 217.0~eV.
The larger capsule moves inward more slowly, and its sonic surface lies farther out in scaled radius, toward the radiation source, where the blowoff is hotter.
Despite the greater optical depth outside the sonic surface, the scaled radiation-temperature profiles remain nearly unchanged near the sonic surface due to re-emission by the ablated plasma.
The sonic warming thus mainly reflects a change in where the temperature is sampled.
The cooler ablation front reduces ablation, while the warmer sonic surface increases the momentum carried away per unit ablated mass.
These effects act in opposite directions on the shell velocity.

\subsection{Momentum carried by the subsonic blowoff}
\label{app:rocket_momentum}

The blowoff plasma between the ablation front and sonic surface remains in pressure communication with the shell and shares its acceleration.
Some of the rocket thrust must therefore accelerate this gas as well as the remaining shell.
We denote its mass by $M_b$.

Both ram pressure and thermal pressure contribute to the exhaust momentum at the sonic surface.
Dividing their sum by the mass flux gives
\begin{equation}
 u_{s,\rm mom}=w_s+\frac{P_s}{\rho_s w_s},\qquad
 w_s=u_s-\dot r_{\rm af}=c_s.
 \label{app:eq:sonic_momentum}
\end{equation}
Here $u_s$ is the radial plasma velocity at the sonic surface, positive outward, and $w_s$ is its velocity relative to the moving ablation front.
$P_s$, $\rho_s$, and $c_s$ are the pressure, density, and sound speed at the sonic surface.
In the source model below we assume $u_{s,\rm mom}\propto\sqrt{T_s}$, following the sound-speed dependence.

The shell loses mass at the rate $-\dot M_r$.
In approximately steady flow, this is also the mass flux through the sonic surface, giving a thrust $-\dot M_r u_{s,\rm mom}$.
Sharing this thrust between the shell and subsonic gas gives\cite{Harrach1984InertialEffects}
\begin{equation}
 (M_r+M_b)\dot V_{\rm sh}\simeq-\dot M_r u_{s,\rm mom}.
 \label{app:eq:force}
\end{equation}

Integrating from $t_1$ to $t_2$ gives the shell velocity gain,
\begin{equation}
 \Delta V_{\rm sh}\simeq
 \int_{t_1}^{t_2}\frac{-\dot M_r u_{s,\rm mom}}{M_r+M_b}\,dt,
 \label{eq:rocket_inertia_integral}
\end{equation}
where $\Delta V_{\rm sh}=V_{\rm sh}(t_2)-V_{\rm sh}(t_1)$.

\begin{figure*}[t]
\centering
\includegraphics[width=\textwidth]{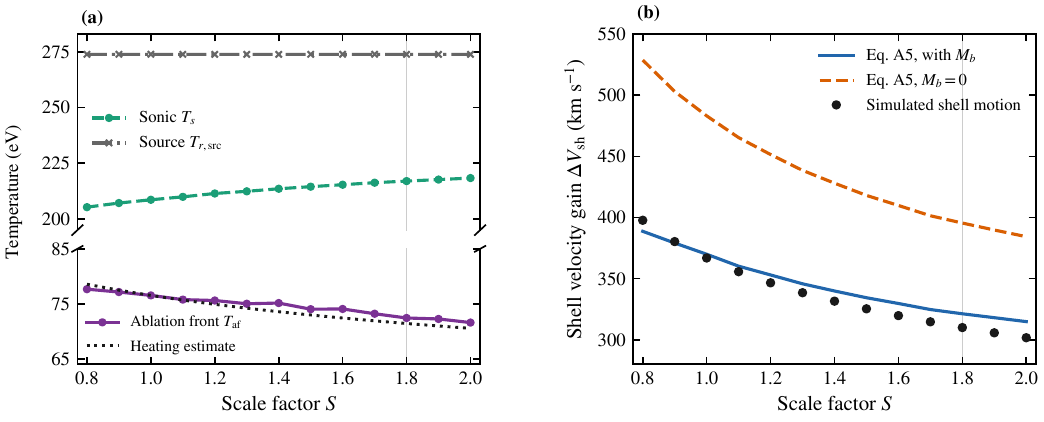}
\caption[Temperature and momentum checks]{Fixed-dopant scan.
(a) Ablation-front, sonic, and source temperatures at $t/S=6$ ns; the dotted curve is Eq.~\eqref{eq:rocket_heating_estimate}, normalized at $S=1$.
The vertical axis omits 85--195~eV.
(b) Shell velocity gain over $0.6\leq t/S\leq9$ ns.
Black circles give the gain from simulated shell motion.
Curves integrate Eq.~\eqref{eq:rocket_inertia_integral} using the simulated $M_r$, $M_b$, and $u_{s,\rm mom}$, including $M_b$ (blue) or setting $M_b=0$ (orange).}
\label{fig:rocket_temperature_inertia}
\end{figure*}

Figure~\ref{fig:rocket_temperature_inertia}(b) tests whether the exhaust momentum and blowoff inertia account for the shell's velocity gain.
The circles give $V_{\rm sh}(t_2)-V_{\rm sh}(t_1)$ from the simulated shell motion.
The curves integrate Eq.~\eqref{eq:rocket_inertia_integral} using the simulated $M_r$, $M_b$, and $u_{s,\rm mom}$ at each scale, with no fitted coefficients.
The interval $0.6\leq t/S\leq9$ ns starts after an outward sonic crossing has formed in every simulation and ends before peak fuel velocity, avoiding the loss of a distinct ablation-front contour late in the larger implosions.
For this check, $M_r$ contains all fuel and the ablator inside the ablation front in Fig.~\ref{fig:rocket_profiles}.
Including $M_b$ gives the velocity gain within 4.4\%; omitting it overpredicts the gain by 27--33\%.

\subsection{A rocket model calibrated at the NIF scale}
\label{app:source_model}

We now use these relations to calculate how the shell velocity and remaining mass change with scale and increased drive.
The model is calibrated to the $S=1$ velocity, remaining mass, and blowoff-mass history.
Each larger capsule then uses its initial size and mass and its applied source pulse, with no further fitting.

\begin{figure*}[t]
\centering
\includegraphics[width=\textwidth]{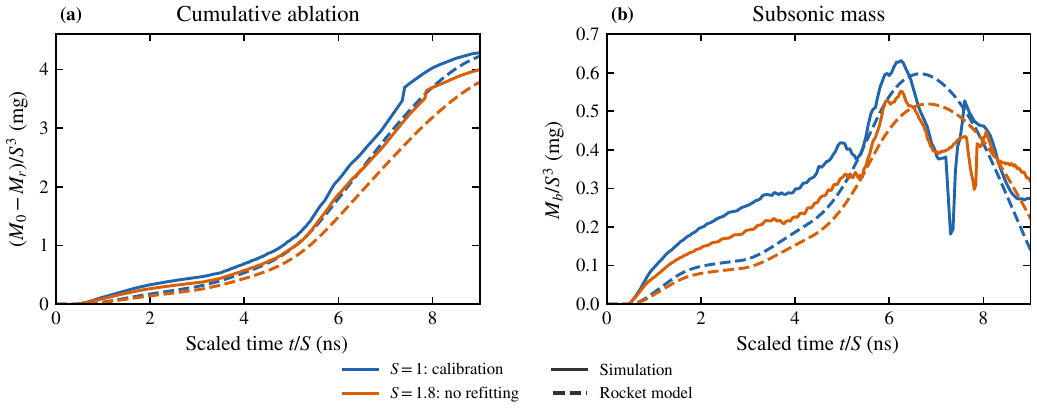}
\caption[Modeled and simulated mass histories]{(a) Cumulative ablated mass and (b) subsonic mass, divided by $S^3$.
Solid curves are simulations; dashed curves are the rocket model with $M_b$.
Only $S=1$ (blue) is used for calibration; $S=1.8$ (orange) uses the same coefficients.}
\label{fig:rocket_mass_history}
\end{figure*}

\begin{figure*}[t]
\centering
\includegraphics[width=\textwidth]{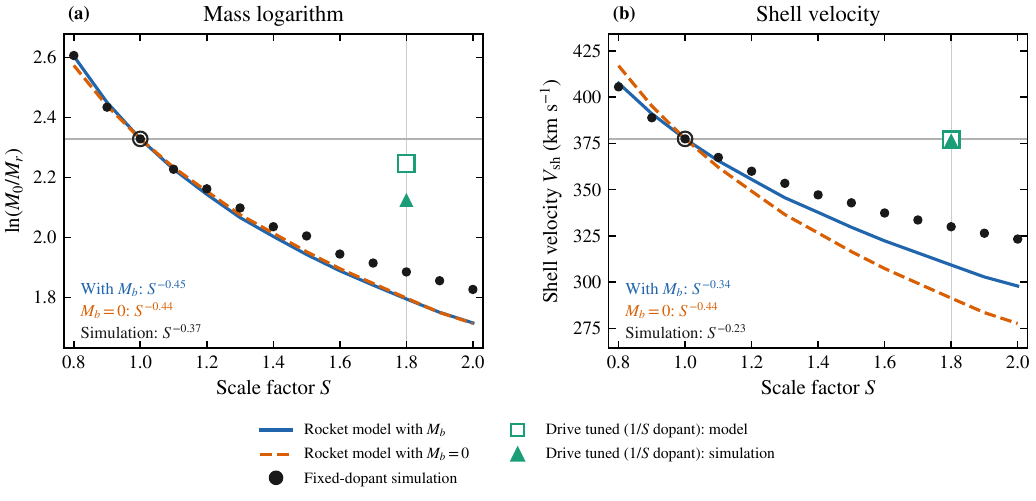}
\caption[Rocket-model scale dependence with and without blowoff inertia]{ Models with $M_b$ (blue) and with $M_b=0$ (orange dashed), compared with fixed-dopant simulations (black circles).
Both models are calibrated to the $S=1$ mass logarithm and shell velocity; the model with $M_b$ also fits $\eta$ to its blowoff-mass history.
(a) Mass logarithm $\ln(M_0/M_r)$ and (b) shell velocity in ${\rm km\,s^{-1}}$.
Other scales use the same coefficients, ending at the peak velocity time from each simulation.
Green symbols show the model with $M_b$ (open square) and simulation (triangle) for the drive-tuned $S=1.8$ case with $1/S$ dopant and a 28.9\% increase in source flux.
Exponents are fits over $0.8\leq S\leq2$.}
\label{fig:rocket_source_prediction}
\end{figure*}

Using $j\propto T_{\rm af}^3$, Eq.~\eqref{eq:rocket_heating_estimate} gives the ablation rate relative to $S=1$ at the same scaled time.
To specify its variation through the pulse, we approximate the baseline ablation-front temperature as following the applied radiation temperature.
We then write
\begin{equation}
 \begin{aligned}
 j(S,\tau)&=j(1,\tau)
 \left[\frac{T_{r,\rm src}(S,\tau)}{T_{r,\rm src}(1,\tau)}\right]^{63/17}S^{-6/17},\\
 j(1,\tau)&=C_j T_{r,\rm src}(1,\tau)^3,\\
 u_{s,\rm mom}(S,\tau)&=C_u\sqrt{T_{r,\rm src}(S,\tau)}.
 \end{aligned}
 \label{app:eq:source_closure}
\end{equation}
The last relation assumes that the sonic temperature follows the source temperature, neglecting the small heating effect from the sonic surface's outward shift shown in Fig.~\ref{fig:rocket_profiles}.

The model ablation radius $r_a$ moves inward at the shell velocity and sets the area over which mass is removed.
Newly ablated material enters the blowoff mass $M_b$ and takes a time $t_b$ to leave through the sonic surface.
We take this time proportional to $r_a/c_s$ and model the outflow as $M_b/t_b$.
With physical time $t=S\tau$, the evolution is
\begin{equation}
 \begin{aligned}
 \dot M_r&=-4\pi r_a^2j,&
 \dot M_b&=-\dot M_r-M_b/t_b,\\
 \dot V_{\rm sh}&\simeq\frac{-\dot M_r u_{s,\rm mom}}{M_r+M_b},&
 \dot r_a&\simeq-V_{\rm sh},
 \end{aligned}
 \label{app:eq:source_evolution}
\end{equation}
with
\begin{equation}
 t_b=\eta r_a/c_s,\qquad
 c_s=\frac{u_{s,\rm mom}}{1+1/\gamma},\qquad\gamma=5/3.
 \label{app:eq:source_residence}
\end{equation}
The dimensionless coefficient $\eta$ sets the time spent in the subsonic layer.
We start at $t=0$ with the full initial mass $M_0$, the outer ablator radius, and $M_b=V_{\rm sh}=0$.
A slower implosion retains a larger ablation area.
The mass balance allows blowoff to accumulate, while the acceleration uses the approximately steady thrust in Eq.~\eqref{app:eq:force}.

We choose $C_j$ and $C_u$ to match the $S=1$ mass logarithm of 2.329 and shell velocity of $377.4\;{\rm km\,s^{-1}}$ at peak fuel velocity.
We choose $\eta$ to match the simulated subsonic-mass history over $0.55\leq t/S\leq9$ ns.
The lower limit is the first saved baseline state with an identifiable sonic surface; the model itself starts at $t=0$.
With temperatures in eV, the fitted values are $C_j=3.657\times10^{-7}\;{\rm g\,cm^{-2}\,\mu s^{-1}\,eV^{-3}}$, $C_u=12.25\;{\rm km\,s^{-1}\,eV^{-1/2}}$, and $\eta=0.0771$.
For comparison, setting $M_b=0$ and fitting the same baseline velocity and mass logarithm gives $C_j=3.336\times10^{-7}\;{\rm g\,cm^{-2}\,\mu s^{-1}\,eV^{-3}}$ and $C_u=9.596\;{\rm km\,s^{-1}\,eV^{-1/2}}$.

Figure~\ref{fig:rocket_mass_history} shows that this simple model captures the overall growth of the ablated mass and the buildup and decline of the subsonic blowoff at both scales.
The solid blue curve in panel (b) is the $S=1$ history used to fit $\eta$.
The detailed time dependence is more complex: by $t/S=3.5$ ns, the $S=1$ model has ablated about 25\% less mass than the simulation, and its subsonic mass is about half the simulated value.

These coefficients are used in Fig.~\ref{fig:rocket_source_prediction} without further fitting.
Each model is evaluated at the peak velocity time from the corresponding simulation.
The model captures the decrease in mass logarithm and shell velocity with scale.
At $S=1.8$, the simulated shell velocity is $330\;{\rm km\,s^{-1}}$, compared with $377\;{\rm km\,s^{-1}}$ at $S=1$.
The model gives $291\;{\rm km\,s^{-1}}$ without $M_b$ and $309\;{\rm km\,s^{-1}}$ with it.
As $M_b/M_r$ falls with scale, less of the thrust accelerates the blowoff, giving the weaker velocity decline and closer agreement with simulation.

This model also matches the velocity recovery from increasing the source flux.
For the drive-tuned $S=1.8$ case with a 28.9\% increase in drive, the same coefficients give $V_{\rm sh}=377\;{\rm km\,s^{-1}}$, compared with $376\;{\rm km\,s^{-1}}$ simulated (green symbols in Fig.~\ref{fig:rocket_source_prediction}).
The model retains 6.4\% of the initial ablator compared with 7.8\% simulated.

\begin{acknowledgments}
This work was performed under the auspices of the U.S. Department of Energy by Lawrence Livermore National Laboratory under Contract No. DE-AC52-07NA27344.
\end{acknowledgments}

\section*{References}

%aipnum4-2.bst 2019-01-14 (MD) hand-edited version of apsrev4-1.bst

\end{document}